\documentclass[
    aps,
    prd,
    twocolumn,
    showpacs,
    nofootinbib,
    amsmath,
    amssymb,
    superscriptaddress,
    floatfix
]{revtex4-2}

\usepackage{graphicx}
\usepackage{xcolor}

\usepackage[
    colorlinks=true,
    linkcolor=blue!80!black,
    citecolor=blue!80!black,
    urlcolor=blue!80!black
]{hyperref}

\usepackage{cleveref}

\begin{document}
 
\title{Radial oscillations and stability of two-fluid compact stars: \\Novel first-order equations, frozen compositions, and avoided crossings}

\author{José C. Jiménez}
\affiliation{Department of Astrophysics, The Brazilian Center for Research in Physics (CBPF),
Rua Dr. Xavier Sigaud, 150, URCA, Rio de Janeiro CEP 22210-180, RJ, Brazil}
\affiliation{Center for Nuclear Research, Department of Physics, Kent State University, Kent, OH 44242 USA}

\author{Ramiro Mamani-Ramirez}
\affiliation{Grupo de Astrof\'isica Te\'orica y Part\'iculas, Escuela Profesional de Física, Universidad Nacional de San Agust\'in de Arequipa,
Av. Independencia S/N, Arequipa 04000, Peru}

\author{Dorota Gondek-Rosińska}
\affiliation{Astronomical Observatory, University of Warsaw, al. Ujazdowskie 4, 00-478 Warsaw, Poland}

\date{\today}

\begin{abstract}

We derive a system of four first-order differential equations formally equivalent to the pair of coupled second-order eigenvalue problems for the radial oscillations of two perfect-fluid compact stars, the so-called Kain-Chandrasekhar equations. Instead of looking for solutions of the radial Lagrangian displacements in the second-order problem which require high computational resources, we now solve the first-order system for the radial displacement and Lagrangian pressure displacement, both for each fluid. We call this system the two-fluid Gondek equations since it generalizes the one-fluid limit. Its first-order structure has the advantange of no needing derivatives of the adiabatic indices while imposing boundary conditions directly on the perturbation variables. Besides, they provide a numerically amenable framework for exploring a wide range of physical parameters and models in a straightforward manner since the computational time is reduced approximately fifthteen times in most cases compared to the Kain-Chandrasekhar equations, even when using tabulated equations of state. As a necessary test, we compared the radial eigenfrequencies of the fundamental mode obtained in Kain's seminal work dealing with dark-matter admixed neutron stars against those computed from our novel equations for which we found perfect agreement and better numerical resolution. Going beyond that, we also considered the case of neutron stars assuming frozen compositions affecting strongly the adiabatic index which plays a key role. As already known in the one-fluid case, the static two-fluid turning point fails even if adding dark matter. Finally, these new set of equations allows us to easily reach regions of high central pressures and identify two-fluid avoided crossings between adjacent radial modes, associated with the mixing of their eigenfunctions due to gravitational coupling between the two fluids.

\end{abstract}

\maketitle
\section{Introduction}

In recent years, neutron stars (NSs) have emerged as valuable laboratories for probing dark matter (DM), leveraging their well-constrained structural and dynamical properties. DM can modify both gravitational-wave \cite{Nelson:2018xtr} and electromagnetic \cite{Miao:2022rqj} signals associated with NSs embedded in dark matter halos, while DM–ordinary matter interactions can alter the underlying equation of state (EoS) \cite{Das:2020vng}. Besides, DM signatures may also provide a smoking gun for exotic compact objects whose nature cannot be uniquely inferred from gravitational-wave observations alone, as illustrated by the GW190814 event \cite{Das:2021yny}. Even a subdominant DM component can affect rapidly rotating NSs, modifying their moments of inertia, equatorial radii, and universal relations \cite{Konstantinou:2024ynd}. Furthermore, hybrid NSs with smooth phase transitions can exhibit appreciable deviations in their mass-radius relations, potentially accessible to forthcoming observations \cite{Wei:2026gcc}. See Refs. \cite{Grippa:2024ach,Jockel:2023rrm} for recent reviews.

Generically, compact stars provide a unique environment for studying matter under extreme densities and strong gravitational fields \cite{Glendenning:2000,Schaffner:2020,Sorensen:2023zkk}. While their equilibrium configurations are determined by the Tolman-Oppenheimer-Volkoff (TOV) equations of hydrostatic equilibrium, the existence of a static solution does not by itself guarantee dynamical stability. Interestingly, radial oscillations provide a method for addressing this question, since the natural eigenfrequencies associated with small radial perturbations characterize the response of the stellar configuration \cite{Harrison:1965abs,Meltzer:1966abs}.

The relativistic theory of radial stellar oscillations was established by S. Chandrasekhar in 1964 \cite{Chandrasekhar:1964}, who studied adiabatic and radial perturbations of spherically symmetric relativistic stars and formulated the corresponding eigenvalue problem for a Lagrangian displacement $\Delta r$, providing a direct connection between the spectrum of radial oscillations and dynamical stability. Subsequent studies reformulated these seminal equations for numerical benefit and applied the new formalisms to realistic compact-star models. For instance, Chanmugam \cite{Chanmugan:1977} solve the pulsation problem for the normalized Lagrangian displacements $\xi=\Delta r /r$ and $\eta=\Delta p/p$, being the last variable related to the pressure $p$. In particular, he studied the fundamental and first excited radial modes of zero-temperature white dwarfs and neutron stars using a set of coupled first order system of equations, emphasizing the role played by the equation of state and the appropriate adiabatic response of the stellar matter. These developments established radial-mode calculations as a practical tool for examining compact-star stability.

A particularly convenient formulation was presented by Gondek et al. \cite{Gondek:1997} in their study of the radial pulsations and stability of protoneutron stars. Building on Chanmugan's work, they managed to rewrite the coupled first-order system of equations just for \(\xi\) and \(\Delta p\) \cite{Gondek:1997}, so that the boundary conditions became much more analytically and computationally amenable. This representation is especially suitable for numerical integration, since the regularity condition at the stellar center and the vanishing of the Lagrangian pressure perturbation at the surface can be imposed directly.

The possibility of compact stars containing more than one matter component, in particular DM, has motivated the extension of the standard one-fluid framework to multifluid systems \cite{Kain:2020}. A particularly relevant example is provided by NSs admixed with DM, where OM and DM may be modeled as distinct perfect fluids coupled uniquely through gravity \cite{Kain:2021}. In this case, each fluid possesses its own thermodynamic variables and radial displacement due to the presence of two four-velocities, while both fluids contribute to the same spacetime.

A major step toward the multifluid problem was taken by B. Kain \cite{Kain:2020}, who derived a system of radial pulsation equations for compact stars composed of an arbitrary number of perfect fluids interacting only through gravity. In this formulation, the contributions of the individual fluids remain explicit, and each matter component is endowed with an independent radial perturbation. The one-fluid limit reduces to the relativistic pulsation problem originally formulated by Chandrasekhar. In that sense, we call these multifluid radial pulsation equations the Kain-Chandrasekhar framework.

More recently, Zhen et al. \cite{Zhen:2024} investigated the radial oscillations of strange quark stars admixed with fermionic DM. Treating strange quark matter and DM as two gravitationally coupled fluids, building on the Chanmugan's work, they rederived and solved numerically the corresponding relativistic two radial oscillation equations. Unfortunately, their work does not follow the correct systematic approach of the Kain-Chandrasekhar equations and the solutions they found have some odd unphysical behavior, that makes their modified pulsation equations unreliable for scanning model parameter spaces.

This motivates us to revisit these developments and carefully formulate the two-fluid radial pulsation problem directly in the first-order variables commonly employed in the Gondek-Haensel-Zdunik approach. In the present work, Sec. \ref{sec:framework} is devoted to derive a coupled first-order system within the Gondek formalism for two perfect fluids. Besides, we display a detailed derivation of another simpler and quicker approach to arrive at the same equations. In Secs. \ref{sec:bcs} and \ref{sec:numerical} we present details about the new pulsation boundary conditions and the numerical procedure for solve them in a numerically efficient manner. Section \ref{sec:results} presents numerical results comparing Kain's results againts ours using the two-fluid Gondek system. Besides, Sec. \ref{sec:results_crossing} discusses the highly nontrivial phenomenon called avoided crossing which was discovered for single-fluid stars but now we analyze its presence in the two-fluid problem. Finally, in Sec. \ref{sec:summary} serves to present a summary and outlook. We use units where $G=\hbar=c=1$, unless otherwise stated.

\section{Two-fluid First-Order (Gondek) Radial Oscillation Equations}
\label{sec:framework}
  
If the interior of a NS admixed with DM is static and spherically symmetric, one has the next line element \cite{Kumar:2025}
\begin{equation}
    ds^2 = -e^{2\Phi(r)} + e^{2\lambda(r)}+r^2 d\Omega ^2,
    \label{eq:metric}
\end{equation}
with $d\Omega^2 = d\theta^2 + \sin^2{\theta} d\phi^2$ and $\Phi(r)$ with $\lambda(r)$ as the radial metric functions. For the present case of two perfect fluids $X$ and $Y$ interacting just gravitationally through the background spacetime, we have the total energy-momentum tensor as
\begin{equation}
    T^{\mu \nu} = \sum_i T^{\mu\nu}_{i=X,Y}= T^{\mu \nu}_X + T^{\mu \nu}_Y,
\end{equation}
where $T^{\mu \nu}_i  = (\epsilon_i + p_i)u_i^\mu u_i^\nu + p_i g^{\mu \nu}$,
$\epsilon_i$ as the energy density, $p_i$ as the pressure, $u^\mu_i$ as the four-velocity and $g$ the metric tensor. Notice that the subscript $i$ represents the $i$-th fluid in the system, i.e. $i=\left\lbrace X,Y \right\rbrace$.

After solving the Einstein's field equations for these inputs 
(with $G^\mu_{\nu}$ as the Einstein tensor \cite{Glendenning:2000}),
\begin{equation}
\vspace{2pt}
G^\mu_{\nu}=8\pi T^\mu_{\nu},
\label{eq:Einstein}
\end{equation}
one obtains the two-fluid TOV equations given by
\cite{Kain:2020,Caballero:2024}.
\begin{equation}
    \frac{dp_i}{dr} = -(\epsilon_i(r) + p_i(r)) \frac{d\Phi}{dr},~~~  \frac{dm_i}{dr} = 4\pi r^2 \epsilon_i(r),
    \label{eq:TOV1}
\end{equation}

\begin{equation}
\frac{d\Phi}{dr} = \frac{m + 4\pi r^3 p}{r(r-2m)},~~\exp(-2\lambda)=1-\frac{2m(r)}{r},
\label{eq:TOV2}
\end{equation}
being $m_i$ the gravitational mass enclosed by the fluid $i$, $p=p_X+p_Y$, $\epsilon=\epsilon_X+\epsilon_Y$, and $m=m_X+m_Y$. As with single fluids, the integration of these structure equations should be done by fixing the central pressures until they reach their null value $p_i(r=R_i)=0$ at $r=R_i$ which serves to obtain the enclosed mass of the corresponding fluid, i.e. $M_i=m_i(R_i)$, where in general $R_X \neq R_Y$. For further details, see Refs. \cite{Kain:2020,Caballero:2024} and Sec. \ref{sec:bcs} below.

In order to answer if these two-fluid TOV solutions are stable against linear and adiabatic radial oscillations, Kain \cite{Kain:2020} started by perturbating the equilibrium solutions, i.e. metric functions and thermodynamics as
\begin{equation}
\begin{aligned}
\Phi(t,r) &= \Phi_0(r)+\delta\Phi(t,r),&
\lambda(t,r) &= \lambda_0(r)+\delta\lambda(t,r),\\
\epsilon_i(t,r) &= \epsilon_{i0}(r)+\delta\epsilon_i(t,r),&
p_i(t,r) &= p_{i0}(r)+\delta p_i(t,r).
\end{aligned}
\end{equation}
where $\delta$ denotes the Eulerian perturbation and the subindex $0$ indicates TOV solutions. From now on, we drop these subindices for clarity. Then, following the path of Ref. \cite{Caballero:2024} of applying separation of variables by assuming that the oscillatory solutions have a harmonic dependence, one is able to obtain the Kain-Chandrasekhar equations for two-fluid radial oscillations \cite{Kain:2020} given by

\begin{widetext}
\begin{equation}
\begin{split}
e^{2(\lambda-\Phi)}(\epsilon_X+p_X)\omega^2\xi_X
={}&
\frac{\partial \mathcal{A}_X}{\partial r}
+
\left(
1+\frac{\epsilon_X+p_X}{\Gamma_Xp_X}
\right)
\frac{d\Phi}{dr}\mathcal{A}_X
\\
&-
4\pi r e^{2\lambda}(\epsilon_X+p_X)
\left(
\frac{d\Phi}{dr}+\frac{1}{r}
\right)
\Big[
\xi_X(\epsilon_X+p_X)
+\xi_Y(\epsilon_Y+p_Y)
\Big]
\\
&-
4\pi r e^{2\lambda}(\epsilon_X+p_X)
\frac{e^\Phi}{r^2}
\Bigg[
\Gamma_Xp_X
\frac{\partial}{\partial r}
\left(r^2\xi_Xe^{-\Phi}\right)
+
\Gamma_Yp_Y
\frac{\partial}{\partial r}
\left(r^2\xi_Ye^{-\Phi}\right)
\Bigg]
\\
&+
\left(4\pi r e^{2\lambda}\right)^2
(\epsilon_X+p_X)
\Big[
\Gamma_Xp_X(\epsilon_Y+p_Y)(\xi_Y-\xi_X)
+
\Gamma_Yp_Y(\epsilon_X+p_X)(\xi_X-\xi_Y)
\Big],
\end{split}
\label{eq:twofluid_X}
\end{equation}
\end{widetext}
where $\xi_i$ are the Lagrangian radial displacements, $\omega^2$ are the two-fluid oscillation squared eigenfrequencies, and $\Gamma_i$ are the adiabatic indices (no heat transfer between the oscillating volume elements) given by
\begin{equation}
\begin{aligned}
\Gamma_i
&=
\frac{n_i}{p_i}
\left(
\frac{\partial p_i}{\partial n_i}
\right)
=
\frac{\epsilon_i+p_i}{p_i}
\left(
\frac{\partial p_i}{\partial\epsilon_i}
\right).
\end{aligned}
\label{eq:gamma}
\end{equation}
with $n_i$ as the proper particle densities and
\begin{equation}
\begin{aligned}
\mathcal{A}_X \equiv{}&
\xi_X(\epsilon_X+p_X)\frac{d\Phi}{dr}
-\Gamma_Xp_X\frac{e^\Phi}{r^2}
\frac{\partial}{\partial r}
\left(r^2\xi_Xe^{-\Phi}\right)
\\
&+4\pi r e^{2\lambda}\Gamma_Xp_X
(\epsilon_Y+p_Y)(\xi_Y-\xi_X).
\end{aligned}
\label{eq:AX}
\end{equation}
Notice that in order to obtain the pulsation equation for fluid $Y$, we just have to exchange the subscripts $X$ and $Y$ in Eq. \eqref{eq:twofluid_X}. This gives us two 2nd-order differential equations to be solved with nontrivial boundary conditions at the center and each fluid's surface, apart from performing 2nd derivatives of the TOV background when building $\Gamma_i$ which becomes highly nontrivial for realistic (tabulated) EoS, thus requiring high computational cost.

\subsection{THE GONDEK'S APPROACH}

Inspired by the work of Gondek et al. \cite{Gondek:1997} to simplify the Sturm-Liouville 2nd-order problem of the radial oscillation of single-fluid stars to a system of first-order differential equations, we reformulate the two-fluid problem of Eq. \eqref{eq:twofluid_X} in the same way by first deriving the two-fluid version of the Chanmugan system of equations \cite{Chanmugan:1977}.

In order to do so, we define the Chanmugan variables $\xi_i \equiv (\Delta r)_i$ and $\eta_i \equiv {\Delta p_i}/{p_i}$, being $\Delta p_i$ the Lagrangian perturbation of the pressure for fluid $i\in (X,Y)$. Then, focusing on the fluid $X$ (where from now on the primes indicate total radial derivatives), it gives

\begin{equation}
\begin{split}
\Delta p_X ={}&
-p_{X}\Gamma_X
\Bigg[
\frac{e^{\Phi}}{r^2}
\partial_r
\left(r^2 e^{-\Phi}\xi_X\right)
\\
&\qquad
-4\pi r e^{2\lambda}
(\epsilon_{Y}+p_{Y})(\xi_Y-\xi_X)
\Bigg],
\end{split}
\label{eq:DeltaPX}
\end{equation}

we get the corresponding Chanmugan variable $\eta_X$ as

\begin{equation}
\begin{split}
p_{X} \eta_X ={}&
-3p_{X}\Gamma_X\left(\frac{\xi_X}{r}\right)
\\
& +p_{X}\Gamma_X r
\left(\frac{\xi_X}{r}\right)\frac{d\Phi}{dr} -
p_{X}\Gamma_X r
\left(
-\frac{\xi_X}{r^2}
+\frac{\xi_X'}{r}
\right)
\\
&+
4\pi r^2 e^{2\lambda}
(\epsilon_{Y}+p_{Y})
p_X \Gamma_X\left(
\frac{\xi_Y}{r}-\frac{\xi_X}{r}
\right).
\end{split}
\raisetag{5\baselineskip}
\end{equation}

Then, using the TOV equations, some tedious algebra and defining $\xi^*_i \equiv \xi_i/r$ in this last equation, we get the first Chanmugan equation for fluid $X$ given by

\begin{equation}
\begin{split}
    \frac{d\xi_X^*}{dr} =
    - \frac{1}{r} \left(3\xi_X^* + \frac{\eta_X}{\Gamma_X}\right) - \frac{dp_{X}}{dr} \frac{\xi_X^*}{(\epsilon_X + p_X)} \\ + 4\pi r e^{2\lambda} (\epsilon_{Y} + p_{Y}) \left(\xi_Y^* - \xi_X^*\right)  
\end{split}
\label{eq:Chanmuganfirst}
\end{equation}

On the other hand, the second Chanmugan equation can be obtained by first putting the TOV equations and first Chanmugan equation for $\xi^*_X$ in Eq. \eqref{eq:AX} to get
\begin{equation}
    \mathcal{A}_X = - r\frac{\xi_X}{r}p_X' + p_X \eta_X
\end{equation}
and
\begin{equation}
\begin{split}
\frac{d \mathcal{A}_X}{d r} ={}&
-r\frac{\xi_X}{r}p_X''
+2\frac{\xi_X}{r}p_X'
+\frac{\eta_X}{\Gamma_X}p_X'
\\
&+r(\epsilon_X+p_X)(\Phi')^2
\frac{\xi_X}{r}
\\
&-4\pi r^2 e^{2\lambda}p_X'
(\epsilon_Y+p_Y)
\left(
\frac{\xi_Y}{r}-\frac{\xi_X}{r}
\right)
\\
&+p_X'\eta_X+p_X \eta_X'.
\end{split}
\label{eq:AX_prime}
\end{equation}

Then, replacing ${d\mathcal{A_X}/}{dr}$, $\mathcal{A_X}$, and properly introducing $r$-factors into Eq. \eqref{eq:twofluid_X}, we obtain

\begin{widetext}
\begin{equation}
\begin{split}
&-p_X'\eta_X-p_X \eta_X'
+e^{2(\lambda-\Phi)}(\epsilon_X+p_X)\omega^2 r\frac{\xi_X}{r}
=
-r\frac{\xi_X}{r}p_X''
+2\frac{\xi_X}{r}p_X'
+\frac{\eta_X}{\Gamma_X}p_X'
+r(\epsilon_X+p_X)(\Phi')^2\frac{\xi_X}{r}
\\
&\quad
-4\pi r^2 e^{2\lambda}p_X'
(\epsilon_{Y}+p_{Y})
\left(
\frac{\xi_Y}{r}-\frac{\xi_X}{r}
\right)
+
\left(
1+\frac{\epsilon_X+p_X}{\Gamma_Xp_X}
\right)
\left(
-r\Phi'\frac{\xi_X}{r}p_X'
+\Phi'p_X \eta_X
\right)
\\
&\quad
-4\pi r^2 e^{2\lambda}
(\epsilon_X+p_X)
\left(
\Phi'+\frac{1}{r}
\right)
\left[
\frac{\xi_X}{r}(\epsilon_X+p_X)
+\frac{\xi_Y}{r}(\epsilon_Y+p_Y)
\right]
\\
&\quad
-4\pi r e^{2\lambda}
(\epsilon_X+p_X)
\frac{e^\Phi}{r^2}
\left[
\Gamma_Xp_X
\frac{\partial}{\partial r}
\left(
r^3\frac{\xi_X}{r}e^{-\Phi}
\right)
+
\Gamma_Yp_Y
\frac{\partial}{\partial r}
\left(
r^3\frac{\xi_Y}{r}e^{-\Phi}
\right)
\right]
\\
&\quad
+
\left(4\pi r e^{2\lambda}\right)^2
(\epsilon_X+p_X) r
\left[
\Gamma_Xp_X(\epsilon_Y+p_Y)
\left(
\frac{\xi_Y}{r}-\frac{\xi_X}{r}
\right)
+
\Gamma_Yp_Y(\epsilon_X+p_X)
\left(
\frac{\xi_X}{r}-\frac{\xi_Y}{r}
\right)
\right].
\end{split}
\label{eq:expanded_AX}
\end{equation}
\end{widetext}


Furthermore, expanding the term $\Phi' p_X \eta_X$ in the second row and using the TOV equations, we get
\begin{equation}
\left(
1+\frac{\epsilon_X+p_X}{\Gamma_Xp_X}
\right)
\Phi' p_X \eta_X
=
\Phi' p_X \eta_X
-\frac{p_X'}{\Gamma_X} \eta_X,
\label{eq:TOV_simplification}
\end{equation}
\vspace{0.5cm}
which when substituted into Eq.~\eqref{eq:expanded_AX} yields


\begin{widetext}
\begin{equation}
\begin{split}
&-p_X'\eta_X-p_X \eta_X'
+e^{2(\lambda-\Phi)}(\epsilon_X+p_X)
\omega^2 r\frac{\xi_X}{r}
=
-r\frac{\xi_X}{r}p_X''
+2\frac{\xi_X}{r}p_X'
+r(\epsilon_X+p_X)(\Phi')^2\frac{\xi_X}{r}
\\
&\quad
-4\pi r^2 e^{2\lambda}p_X'
(\epsilon_{Y}+p_{Y})
\left(
\frac{\xi_Y}{r}-\frac{\xi_X}{r}
\right)
+\Phi' p_X \eta_X
-
\left(
1+\frac{\epsilon_X+p_X}{\Gamma_Xp_X}
\right)
r\Phi'\frac{\xi_X}{r}p_X'
\\
&\quad
-4\pi r^2 e^{2\lambda}
(\epsilon_X+p_X)
\left(
\Phi'+\frac{1}{r}
\right)
\left[
\frac{\xi_X}{r}(\epsilon_X+p_X)
+\frac{\xi_Y}{r}(\epsilon_Y+p_Y)
\right]
\\
&\quad
-4\pi r e^{2\lambda}
(\epsilon_X+p_X)\frac{e^\Phi}{r^2}
\left[
\Gamma_Xp_X
\frac{\partial}{\partial r}
\left(
r^3\frac{\xi_X}{r}e^{-\Phi}
\right)
+
\Gamma_Yp_Y
\frac{\partial}{\partial r}
\left(
r^3\frac{\xi_Y}{r}e^{-\Phi}
\right)
\right]
\\
&\quad
+
\left(4\pi r e^{2\lambda}\right)^2
(\epsilon_X+p_X) r
\left[
\Gamma_Xp_X(\epsilon_Y+p_Y)
\left(
\frac{\xi_Y}{r}-\frac{\xi_X}{r}
\right)
+
\Gamma_Yp_Y(\epsilon_X+p_X)
\left(
\frac{\xi_X}{r}-\frac{\xi_Y}{r}
\right)
\right].
\end{split}
\label{eq:expanded_AX_2}
\end{equation}
\end{widetext}

Besides, after again using the TOV and first Chanmugan equations, one has that the third row is

\begin{widetext}
\begin{equation}
\begin{split}
&4\pi r e^{2\lambda}(\epsilon_X+p_X)
\frac{e^\Phi}{r^2}
\Bigg[
\Gamma_X p_X
\frac{\partial}{\partial r}
\left(
r^3\frac{\xi_X}{r}e^{-\Phi}
\right)
+\Gamma_Y p_Y
\frac{\partial}{\partial r}
\left(
r^3\frac{\xi_Y}{r}e^{-\Phi}
\right)
\Bigg]
\\
&\qquad =
-p_X\eta_X-p_Y\eta_Y
+4\pi r^2e^{2\lambda}
\Bigg[
\Gamma_Xp_X(\epsilon_Y+p_Y)
\left(
\frac{\xi_Y}{r}-\frac{\xi_X}{r}
\right)
+\Gamma_Yp_Y(\epsilon_X+p_X)
\left(
\frac{\xi_X}{r}-\frac{\xi_Y}{r}
\right)
\Bigg].
\end{split}
\label{eq:working_term}
\end{equation}
\end{widetext}

By introducing this Eq. \eqref{eq:working_term}, simplifying terms, using the TOV equations, do some long tediuous algebra, defining
$\xi^{*}_i=\xi_i/r$ and factorize those terms dependent on $\eta_X$ and $\eta_Y$, we obtain the second Chanmugam
equation

\begin{widetext}
\begin{equation}
\begin{split}
\eta_X' ={}&
\eta_X
\left[
-\frac{p_X'}{p_X}\frac{\epsilon_X}{\epsilon_X+p_X}
-4\pi r e^{2\lambda}(\epsilon_X+p_X)\right]
-4\pi r e^{2\lambda}(\epsilon_X+p_X)
\frac{p_Y}{p_X}{\eta_Y}
\\
&+
\xi_X^{*}\Bigg\{
e^{2(\lambda-\Phi)}
(\epsilon_X+p_X)\omega^2 r
-4p_{X}'
-8\pi r e^{2\lambda}
(\epsilon_X+p_X)(p_X+p_Y)
+\frac{r\left(p_{X}'\right)^2}{\epsilon_X+p_X}\Bigg\}
\\
&\qquad
+4\pi r e^{2\lambda}
(\epsilon_X+p_X)(\epsilon_Y+p_Y)
(\xi_Y^{*}-\xi_X^{*}).
\end{split}
\label{eq:Chanmugansecond}
\end{equation}
\end{widetext}

It is worth to point out that Ref. \cite{Zhen:2024} obtained similar equations although with various additional but incorrect terms that do not cancel and that when solved introduce artificial unphysical effects in their results like discontinuities in the two-fluid frequencies. Other than that, these equations have boundary conditions that are difficult to interpret physically as well as they are computationally unfriendly. Besides, if one is interested in dealing with discontinuous phase transitions, the formalism is not designed for those systems, where the interface junction conditions become highly nontrivial to be imposed and no past work in the literature derived these conditions in the Chanmugan variables \cite{Pereira:2018}. This motivates us to go beyong this formalism and instead work with the Gondek variable $\Delta p_i$  \cite{Gondek:1997}, whose boundary conditions are more easy to interpreted and implemented numerically.

Following the path used by Gondek et al. \cite{Gondek:1997}, we just replace $\eta_i = {\Delta p_i}/{p_i}$ whenever it appears on both Chanmugan equations. Then, after some lenghty algebra, use of the TOV equations, and renaming $\xi^*$ by $\xi$, we obtain the two-fluid Gondek system of equations taking the following form (where we have put back the constants to easily verify the consistency of the units)
\begin{widetext}
\begin{subequations}
\begin{align}
\frac{d\xi_X}{dr} &=
-\frac{1}{r}\left(3\xi_X+\frac{\Delta p_X}{\Gamma_X p_X}\right)
-\frac{p'_X \xi_X}{\epsilon_X+p_X}+ \frac{4\pi G}{c^4} r e^{2\lambda}(\epsilon_Y+p_Y)
(\xi_Y-\xi_X),
\label{eq:Gondekfirst}
\\[1em]
\frac{d\Delta p_X}{dr} &=
\xi_X\Bigg[\frac{\omega^2}{c^2}
e^{2(\lambda-\Phi)}
(\epsilon_X+p_X)r
-4p_X'- \frac{4\pi G}{c^4} r e^{2\lambda}
(\epsilon_X+p_X)(2p_X+3p_Y+\epsilon_Y)
+\frac{r(p_X')^2}{\epsilon_X+p_X}
\Bigg]
\nonumber\\
&\quad
+\Delta p_X
\left[
\frac{p_X'}{\epsilon_X+p_X}
- \frac{4\pi G}{c^4} r e^{2\lambda}(\epsilon_X+p_X)
\right]+ \frac{4\pi G}{c^4} r e^{2\lambda}(\epsilon_X+p_X)
\left[(\epsilon_Y+p_Y)\xi_Y-\Delta p_Y\right].
\label{eq:Gondeksecond}
\end{align}
\end{subequations}
\end{widetext}
These equations represent the central contribution of the present work since it is easy to see their simplicity and minor extension compared to the one-fluid case. This is in marked constrast to the system of eigenvalue problems derived by Kain \cite{Kain:2020} and which required high computational performance. Besides, notice that Chanmugan Eqs. \eqref{eq:Chanmuganfirst}--\eqref{eq:Chanmugansecond} and Gondek Eqs. \eqref{eq:Gondekfirst}--\eqref{eq:Gondeksecond} preserve symmetry, i.e. in order to get the pulsation equations for the fluid $Y$, it is only necessary to substitute $X \xrightarrow{} Y$. On the other hand, if we put $X = Y$ in the thermodynamic and perturbation variables, we recover the Gondek system of equations for a single fluid. However, if just the pulsation indices are equal but not the thermodynamic quantities, then the problem is still a two-fluid problem for two different matter contents, as already pointed out by Kain \cite{Kain:2020}. Additionally, the reader can see that no derivatives of the adiabatic indices appear in these equations, thus reducing greatly the computational cost.

\subsection{AN ALTERNATIVE QUICKER APPROACH}

The form taken by Gondek's two-fluid equations does not differ significantly
from Gondek's single-fluid system: they merely incorporate coupling terms.
However, the simplicity and appearance of symmetrical terms inherent in these equations raises the question of whether they can be derived
directly from Einstein's field equations instead of starting from the Kain-Chandrasekhar system.

Before outlining this derivation, a word of caution is in order: the motivation for it came from examining the final form of Gondek's system of equations in Eqs.  \eqref{eq:Gondekfirst}--\eqref{eq:Gondeksecond} as derived via the original Gondek's route. Without that insight, the procedure below would not have been clear, systematic and perhaps not even possible.

Starting from Einstein's field Eqs. \eqref{eq:Einstein} for two perfect fluids $i\in\{X,Y\}$, one gets
\begin{equation}
G_t^t
=
-\frac{1}{r^2}
+
e^{2\lambda}
\left(
\frac{1}{r^2}
-\frac{2\lambda'}{r}
\right).
\label{eq:Einsteintt}
\end{equation}
\begin{equation}
G_r^r
=
-\frac{1}{r^2}
+
e^{-2\lambda}
\left(
\frac{1}{r^2}
+\frac{2\Phi'}{r}
\right).
\label{eq:Einsteinrr}
\end{equation}
\begin{equation}
G_r^t
=
-\frac{2}{r}
e^{-2\phi}\frac{d\lambda}{dt} .
\label{eq:Einsteinrt}
\end{equation}
Then, by defining
\begin{equation}
\begin{aligned}
h_i &= \epsilon_i+p_i,
&
E &= \epsilon_X+\epsilon_Y,
\\
P &= p_X+p_Y,
&
H &= h_X+h_Y=E+P,
\end{aligned}
\label{eq:definitions}
\end{equation}
Eqs. \eqref{eq:Einsteintt}--\eqref{eq:Einsteinrr}
as well as the radial conservation law of each $T^{\mu\nu}_i$ yield
\begin{equation}
\lambda'
=
\frac{1-e^{2\lambda}}{2r}
+{4\pi}
r e^{2\lambda}E .
\label{eq:lambda}
\end{equation}
\begin{equation}
\Phi'
=
\frac{e^{2\lambda}-1}{2r}
+{4\pi}
r e^{2\lambda}P .
\label{eq:Phi}
\end{equation}
\begin{equation}
p_i'=-h_i\Phi' .
\label{eq:TOVsimple}
\end{equation}
Besides, one can define the following convenient auxiliary quantities: $A
={4\pi}re^{2\lambda}$ and $f=\Phi'$. Then
\begin{equation}
\begin{aligned}
\lambda'+f &= AH,
&
p_i'&=-h_i f,
\\
P'&=-Hf,
&
A'&=
A\left(
\frac{1}{r}+2\lambda'
\right),
\end{aligned}
\label{eq:auxiliaryrelations}
\end{equation}
and
\begin{equation}
f'
=
AHf
-2f^2
-\frac{2f}{r}
+
\frac{A}{r}(H+2P).
\label{eq:fprime}
\end{equation}
If we define the Lagrangian radial displacements as\footnote{Not to be confused with the Chanmugan $\eta_i$ discussed previously.}
\begin{equation}
\eta_i(t,r)
=
\delta r_i(t,r)
=
r\xi_i(r)e^{i\omega t}.
\label{eq:eta}
\end{equation}
and 
\begin{equation}
\delta q(t,r)
=
\delta q(r)e^{i\omega t}.
\label{eq:deltq}
\end{equation}
for any other perturbed quantity $q$, we get

\begin{equation}
\begin{aligned}
\Delta_i q_i
&=
\delta q_i+\eta_iq_i',
\\
D_i
&\equiv
\Delta p_i
\equiv
\Delta_i p_i
=
\delta p_i+\eta_i p_i'.
\end{aligned}
\label{eq:perturbations}
\end{equation}

By the four-velocity normalizations and their components for each fluid, the components of each $T^{\mu\nu}_i$ in Eqs.~\eqref{eq:Einsteintt}--\eqref{eq:Einsteinrt}, and some algebra, we
obtain the relations
\begin{equation}
\begin{aligned}
\delta\lambda'
&=
A\delta E
+
\left(
2\lambda'-\frac{1}{r}
\right)\delta\lambda,
&
\delta E
&=
\sum_i\delta\epsilon_i .
\end{aligned}
\label{eq:complementlambda}
\end{equation}
\begin{equation}
\begin{aligned}
\delta\Phi'
&=
A\delta P
+
\left(
2f+\frac{1}{r}
\right)\delta\lambda,
&
\delta P
&=
\sum_i\delta p_i.
\end{aligned}
\label{eq:potencialgravitatorio}
\end{equation}
\begin{equation}
\delta\frac{d\lambda}{dt}
=
-A\sum_i h_i\frac{d\eta_i}{dt} .
\label{eq:deltalambdadot}
\end{equation}
In particular, the $tr$ component implies
\begin{equation}
\partial_t
\left(
\delta\lambda
+
A\sum_i h_i\eta_i
\right)
=0.
\label{eq:constraint}
\end{equation}
Then, the adiabatic fluid's response is (see Eq. \eqref{eq:gamma})

\begin{equation}
\begin{aligned}
\Delta_i\epsilon_i
&=
h_i\frac{\Delta_i n_i}{n_i},~~~
\Delta p_i=
\Gamma_i p_i
\frac{\Delta_i n_i}{n_i},
\end{aligned}
\label{eq:adiabatic}
\end{equation}
and the Eulerian perturbations become ($k_i \equiv \Gamma_i p_i$)
\begin{equation}
\begin{aligned}
\delta p_i
&=
D_i-\eta_i p_i',
~~
\delta\epsilon_i
&=
\frac{h_i}{k_i}D_i-\eta_i\epsilon_i'.
\end{aligned}
\label{eq:complement}
\end{equation}

where $h_i>0$ and $k_i\neq0$. Besides, particle number conservation yields
\begin{equation}
\begin{aligned}
\frac{\Delta_i n_i}{n_i}
&=
-\left[
\eta_i'
+
\left(
\frac{2}{r}+\lambda'
\right)\eta_i
+
\delta\lambda
\right],
\\
\frac{D_i}{k_i}
&=
-\left[
\eta_i'
+
\left(
\frac{2}{r}+\lambda'
\right)\eta_i
+
\delta\lambda
\right].
\end{aligned}
\label{eq:complement2}
\end{equation}
On the other hand, Eqs.~\eqref{eq:complement}--\eqref{eq:complement2} yield
\begin{equation}
\delta E
=
-B'
-
\left(
\frac{2}{r}+\lambda'+f
\right)B
-
H\delta\lambda,
\label{eq:deltaE}
\end{equation}
that when replaced in Eq.~\eqref{eq:complementlambda} gives
\begin{equation}
\delta\lambda
=
-A\sum_i h_i\eta_i
=
-ArS,
~~
S\equiv
h_X\xi_X+h_Y\xi_Y .
\label{eq:36}
\end{equation}
Then, substituting Eqs.~\eqref{eq:36} and Eulerian perturbation of the total pressure 
\begin{equation}
\begin{aligned}
\delta P
&=
D_X+D_Y-\sum_i\eta_i p_i'
\\
&=
D_X+D_Y+fB
\\
&=
D_X+D_Y+rfS .
\end{aligned}
\label{eq:37}
\end{equation}
into Eq.~\eqref{eq:potencialgravitatorio} yields
\begin{equation}
\delta\Phi'
=
A(D_X+D_Y+rfS)
-
Ar
\left(
2f+\frac{1}{r}
\right)S,
\label{eq:deltaPhi}
\end{equation}
which might be simplified after employing $\eta_i=r\xi_i$ and Eq.
\eqref{eq:complement2} to give for $\xi_i'$ the compact expression
\begin{equation}
\xi_i'
=
-\frac{1}{r}
\left(
3\xi_i+\frac{D_i}{k_i}
\right)
+
f\xi_i
+
A(S-H\xi_i),
\label{eq:xiprime}
\end{equation}
and even more if we recognize that for $j\neq i$, one has
\[
S-H\xi_i
=
h_j(\xi_j-\xi_i),
\]
which becomes
\begin{equation}
\xi_i'
=
-\frac{1}{r}
\left(
3\xi_i+\frac{D_i}{k_i}
\right)
+
f\xi_i
+
Ah_j(\xi_j-\xi_i),
\label{eq:gondek-first}
\end{equation}
and Gondek's Eq. \eqref{eq:Gondeksecond} for $\xi_i$ is obtained after returning to the original variables and factors.

In order to obtain Gondek's second equation for $\Delta p_i$, one must first recognize the following relations:
\begin{equation}
\eta_i'
=
\xi_i+r\xi_i'
=
-2\xi_i
-\frac{D_i}{k_i}
+rf\xi_i
+Ar(S-H\xi_i).
\label{eq:etaprime}
\end{equation}
and the radial component of energy-momentum conservation as
\begin{equation}
\begin{aligned}
0
={}&
\nabla_\mu(T_i)^\mu{}_r
=
\partial_t(T_i)^t{}_r
+
\partial_r(T_i)^r{}_r
+
\left(\frac{d\Phi}{dt}+\frac{d\lambda}{dt}\right)(T_i)^t{}_r
\\
&\hspace{-0.8cm}+
\Phi'
\left[
(T_i)^r{}_r-(T_i)^t{}_t
\right]
+
\frac{1}{r}
\left[
2(T_i)^r{}_r
-(T_i)^\theta{}_\theta
-(T_i)^\phi{}_\phi
\right],
\end{aligned}
\label{eq:conservation}
\end{equation}
where one can easily recognize that the term with time derivatives of the metric functions is of second order and the last bracket cancels out to first order due to isotropy. By substituting the components of the energy-momentum tensor and subtracting
$p_i'+h_if=0$, we get
\begin{equation}
{h_i}
e^{2(\lambda-\Phi)}
\frac{d^2\eta_i}{dt^2}
+
\delta p_i'
+
f(\delta\epsilon_i+\delta p_i)
+
h_i\delta\Phi'
=0 .
\label{eq:eulerperturbation}
\end{equation}
Since ${d^2\eta_i/dt^2}=-\omega^2\eta_i$ due to the assumption of harmonic oscillations and defining $\mathcal{W}\equiv{\omega^2}e^{2(\lambda-\Phi)}$ yields
\begin{equation}
\mathcal{W}h_i\eta_i
=
\delta p_i'
+
f(\delta\epsilon_i+\delta p_i)
+
h_i\delta\Phi' .
\label{eq:eulerW}
\end{equation}
Then, one can replace the Eulerian perturbations by $D_i$ and $\eta_i$ through
Eq.~\eqref{eq:complement} to give
\begin{equation}
\delta p_i'
=
D_i'
-
\eta_i'p_i'
-
\eta_i p_i'' .
\label{eq:deltapprime}
\end{equation}
Furthermore, taking into account that
\begin{equation}
\delta\epsilon_i+\delta p_i
=
\left(
1+\frac{h_i}{k_i}
\right)D_i
-
\eta_i h_i' .
\label{eq:deltaepsplusp}
\end{equation}
and after substituting and solving for $D_i'$, one obtains
\begin{equation}
\begin{aligned}
D_i'
={}&
\mathcal{W}h_i\eta_i
+
\eta_i'p_i'
+
\eta_i p_i''
\\
&-
f
\left(
1+\frac{h_i}{k_i}
\right)D_i
+
f\eta_i h_i'
-
h_i\delta\Phi' .
\end{aligned}
\label{eq:Dprime}
\end{equation}
Using the relationships between the pressure gradient and our auxiliary
function $f$, substituting $\eta_i=r\xi_i$, and some algebra, this
equation becomes
\begin{equation}
\begin{aligned}
D_i'
={}&
h_i
\left[
r\mathcal{W}
+
4f
+
rf^2
-
2AP
\right]\xi_i
\\
&-
fD_i
-
Ah_i(D_X+D_Y)
\\
&+
Ah_i h_j(\xi_j-\xi_i).
\end{aligned}
\label{eq:Dprime2}
\end{equation}
where $j\neq i$. Then, by returning to the original variables, we recover Gondek's second Eq. \eqref{eq:Gondeksecond} for $\Delta p_i$.

Notice that this new approach is analogous to starting from the final expression for the Eulerian pressure perturbation $\delta p_i$ used by Kain and Chandrasekhar (and most works in the literature), but instead of performing two consecutive changes of variable, we define the Gondek's variable $(\xi_i$ and $\Delta p_i)$ and other first-order relations (metric and thermodynamic) from the outset.

\section{Two-fluid BOUNDARY CONDITIONS}
\label{sec:bcs}

The equilibrium configurations used as backgrounds for the radial perturbations are obtained by numerically integrating the two-fluid TOV equations. Each stellar model is specified by a pair of central pressures, $p_X(0)=p^c_{X}$ and $p_Y(0)=p^c_{Y}$ which, through the corresponding equations of state, determine the central energy densities $\epsilon^c_{X}$ and $\epsilon^c_{Y}$. Then, 
the system is then integrated outward while both fluids are present.
The surface of each component is determined independently by the
vanishing of its pressure, $p_X(R_X)=0$ and $p_Y(R_Y)=0$.
In general, $R_X$ and $R_Y$ need not coincide. If, for instance,
$R_X<R_Y$, fluid $X$ reaches its surface first and its contribution
is removed from the subsequent integration, while the remaining
equilibrium equations are evolved until fluid $Y$ reaches its own
surface at $R_Y$. The analogous procedure is followed when
$R_Y<R_X$. The total stellar radius is therefore defined as $R=\max(R_X,R_Y)$ and the corresponding gravitational mass is evaluated at the
outermost surface as  $M=m(R)$. Thus, for each pair $(p^c_{X},p^c_{Y})$, this procedure provides the complete equilibrium background required by the pulsation problem, namely the radial profiles of the pressures, energy densities, metric functions, and other quantities entering the oscillation
equations.

For the two-fluid Gondek's system of equations, there are now two central boundary conditions at the stellar center given by
\begin{equation}
\begin{split}
    \Delta p_i (r = 0) &= -3(\xi_i \Gamma_i p_i)_{r=0}, \\
    \xi_i(r = 0) &= 1 ,
\label{eq:firstbc}
\end{split}
\end{equation}
where again $i=\left\lbrace X,Y \right\rbrace$. The first condition of Eq.  \eqref{eq:firstbc} is required in order to ensure regularity by ensuring a  vanishing factor of the term $1/r$. The second boundary condition in Eq.  \eqref{eq:firstbc} results from the common normalization of eigenfunctions, although it does not need to be equal to 1. Furthermore, there is a boundary condition at the surface for both fluids, where the pressure Lagrangian displacement perturbation disappears when the pressure reaches the surface. So for both fluids when their surface is reached, one has
\begin{equation}
    \Delta p_i (r = R_i) = 0 ~~{\rm for}~~i=\left\lbrace X,Y \right\rbrace,
\end{equation}
where $R_X$ and $R_Y$ are the radius for the $X$ and $Y$ fluids, correspondingly. Notice that this set of boundary conditions is computationally friendly, requires no further derivatives, and is easy to interpret physically. 

As proven for this two-fluid framework \cite{Caballero:2024}, the dynamical stability of each two-fluid equilibrium configuration is determined from the lowest eigenvalue of the radial pulsation spectrum. In that sense, if one assumes a harmonic time dependence of the perturbations, the sign of $\omega^2$ determines the behavior of the corresponding radial mode. For a stable configuration, all radial eigenvalues must satisfy $\omega_n^2 > 0$ such that the perturbations remain oscillatory. In particular, the
stability of the configuration is controlled by the fundamental
mode, corresponding to the lowest eigenvalue $\omega_0^2$. Besides, $ \omega_0^2 = 0$ indicates marginal stability and $\omega_0^2 < 0$ the onset to instability. When $\omega_0^2<0$, the frequency becomes purely imaginary and the time dependence of the corresponding perturbation contains an
exponentially growing/shrinking contribution. The equilibrium configuration
is therefore unstable against radial perturbations.

For the two-fluid system considered here, the equilibrium
configurations form a two-dimensional parameter \cite{Kain:2021} space that can be parametrized by a pair of central pressures for each fluid like $(p^c_{X},p^c_{Y})$. Then, the fundamental-mode eigenvalue is given by
\begin{equation}
    \omega_0^2
    =
    \omega_0^2(p^c_{X},p^c_{Y}).
\end{equation}
Besides, this allows us to define the dynamical stability boundary as the curve in this 2D plane (rather than a single point as in a single fluid) where \cite{Kain:2021}
\begin{equation}
    \omega_0^2(p^c_{X},p^c_{Y})=0.
\label{eq:stability_boundary}
\end{equation}
This condition separates regions of the equilibrium parameter space
with $\omega_0^2>0$ from those with $\omega_0^2<0$. In practice, the
boundary is located by tracking the fundamental mode along sequences
of neighboring equilibrium configurations and identifying the points
at which $\omega_0^2$ changes sign. The zero-frequency configuration
is subsequently refined using the same root-finding procedure
employed for the pulsation eigenvalue problem. 

Higher-frequency eigenvalues are classified as excited modes and are followed continuously throughout the parameter space of equilibrium configurations.
We found that these excited eigenfrequencies satisfy the ordering of the discrete spectrum as
\begin{equation}
\omega_0^2 < \omega_1^2 < \omega_2^2 < \cdots < \omega_n^2,
\label{eq:eigenvalue_spectrum}
\end{equation}
where $\omega_{n\geq 1}^2$ denotes the excited-mode eigenfrequencies. It should be keep in mind that for each eigenvalue, one also obtains the associated eigenfunctions,
\begin{equation}
\left\{
\xi_X^{(n)}(r),
\Delta p_X^{(n)}(r),
\xi_Y^{(n)}(r),
\Delta p_Y^{(n)}(r)
\right\}.
\end{equation}
For a single perfect fluid, the Sturm-Liouville structure of the
radial pulsation problem provides a direct correspondence between
the mode number and the number of nodes of the displacement
eigenfunction. However, in the coupled two-fluid problem, the two
displacement functions need not possess identical nodal structures.
Consequently, node counting is used as an auxiliary diagnostic rather
than as the sole criterion for mode identification.

Then, the mode identification is done by combining the
ordering of the eigenvalues with the nodal behavior of
$\xi_X(r)$ and $\xi_Y(r)$. When equilibrium configurations are varied
continuously, the corresponding eigenvalues and eigenfunctions are
also tracked continuously. This procedure is particularly useful in
regions where different mode families approach one another \cite{Gondek:1999} (see Sec. \ref{sec:results_crossing} below for more on this point) or where one of the two fluids dominates the oscillation amplitude.

\section{Numerical Procedure}
  \label{sec:numerical}

Once an equilibrium configuration is obtained from the two-fluid TOV equations, the solutions are used as the static background for the integration of
the pulsation equations. In particular, the quantities
$p_i(r)$, $\epsilon_i(r)$, $\Gamma_i(r)$, $\Phi(r)$, and
$\lambda(r)$ (with $i=X,Y$) are evaluated along the equilibrium
solution and enter the coefficients of the perturbation system. Introducing the perturbation vectors
\begin{equation}
\mathbf{D}_X(r)
=
\begin{pmatrix}
\xi_X(r) \\
\Delta p_X(r)
\end{pmatrix}~~{\rm and}~~
\mathbf{D}_Y(r)=
\begin{pmatrix}
\xi_Y(r) \\
\Delta p_Y(r)
\end{pmatrix}
\label{eq:pulsation_vector}
\end{equation}
allow us to write Eqs. \eqref{eq:Gondekfirst}--\eqref{eq:Gondeksecond} in a compact form as
\begin{equation}
\frac{d}{dr}
\begin{pmatrix}
\mathbf D_X\\
\mathbf D_Y
\end{pmatrix}
=
\begin{pmatrix}
\mathbf A_X (\omega^2) & \mathbf C_{XY}\\
\mathbf C_{YX} & \mathbf A_Y (\omega^2)
\end{pmatrix}
\begin{pmatrix}
\mathbf D_X\\
\mathbf D_Y
\end{pmatrix},
\label{eq:two_component_matrix}
\end{equation}
where the diagonal blocks are
\begin{equation}
\mathbf A_X(\omega^2)=
\begin{pmatrix}
-\dfrac{3}{r}
-\dfrac{p_X'}{\epsilon_X+p_X}
-A(\epsilon_Y+p_Y)
&
\dfrac{-1}{r\Gamma_Xp_X}
\\[3mm]
B_X (\omega^2)&C_X
\end{pmatrix},
\end{equation}
while the two-fluid coupling terms are
\begin{equation}
\mathbf C_{XY}
=
A
\begin{pmatrix}
\epsilon_Y+p_Y&0\\
(\epsilon_X+p_X)(\epsilon_Y+p_Y)&-(\epsilon_X+p_X)
\end{pmatrix},
\end{equation}
\begin{equation}
\begin{aligned}
C_X &\equiv
\frac{p_X'}{\epsilon_X+p_X}
-A(\epsilon_X+p_X),
\\[1mm]
B_X &\equiv
{\omega^2 r}e^{2(\lambda-\Phi)}
(\epsilon_X+p_X)-4p_X'
\\[-1mm]
&\quad
-A(\epsilon_X+p_X)
(2p_X+3p_Y+\epsilon_Y)
+\frac{r(p_X')^2}{\epsilon_X+p_X}.
\end{aligned}
\label{eq:matrix_coefficients}
\end{equation}

The corresponding coefficients for fluid $Y$, i.e. $\left\lbrace {\mathbf A_Y}, {\mathbf C_{YX}}, C_Y, B_Y \right\rbrace$ can be obtained just by switching $X \leftrightarrow Y$ in all the corresponding quantities for fluid $X$.

The equilibrium and pulsation equations were integrated numerically in C++ using an adaptive Runge-Kutta method. The radial step is dynamically adjusted according to the local integration error, while an upper bound on the step size is imposed to ensure an accurate determination of the fluid surfaces. For each equilibrium model, the pulsation equations are solved for
trial values of $\omega^2$ and of the relative central amplitude. Notice that the overall normalization of the amplitudes does not affect
the eigenfrequency spectrum since what is physically relevant for the
two-fluid problem are  their relative central amplitudes.
The corresponding surface residuals are evaluated at $R_X$ and
$R_Y$, and the trial parameters are iteratively refined until both
boundary conditions are simultaneously satisfied. The search is
performed directly in $\omega^2$, which allows stable, marginally
stable, and unstable configurations to be treated without changing
the numerical formulation.

\begin{figure*}[t!]
\begin{center}
\hbox{\includegraphics[width=0.5\textwidth]{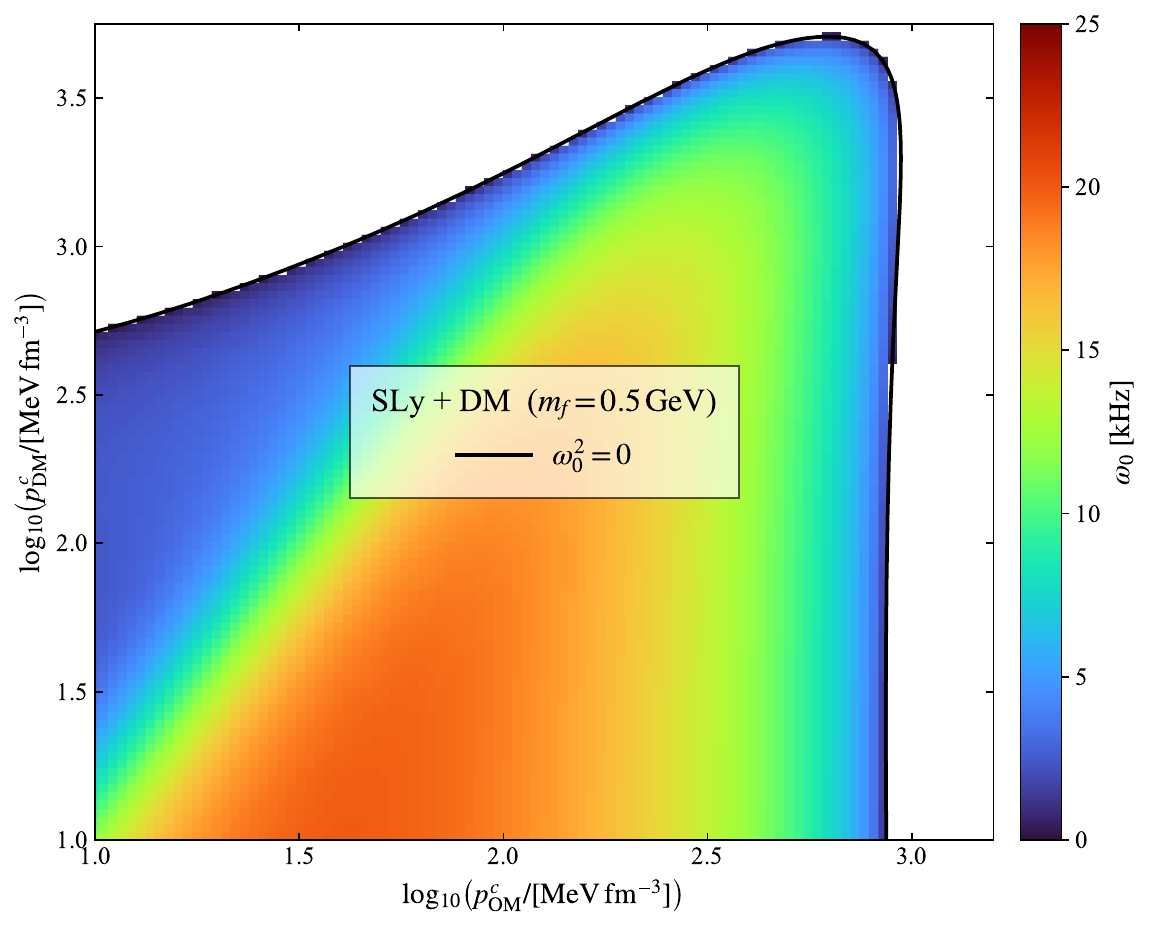}
	  \includegraphics[width=0.5\textwidth]{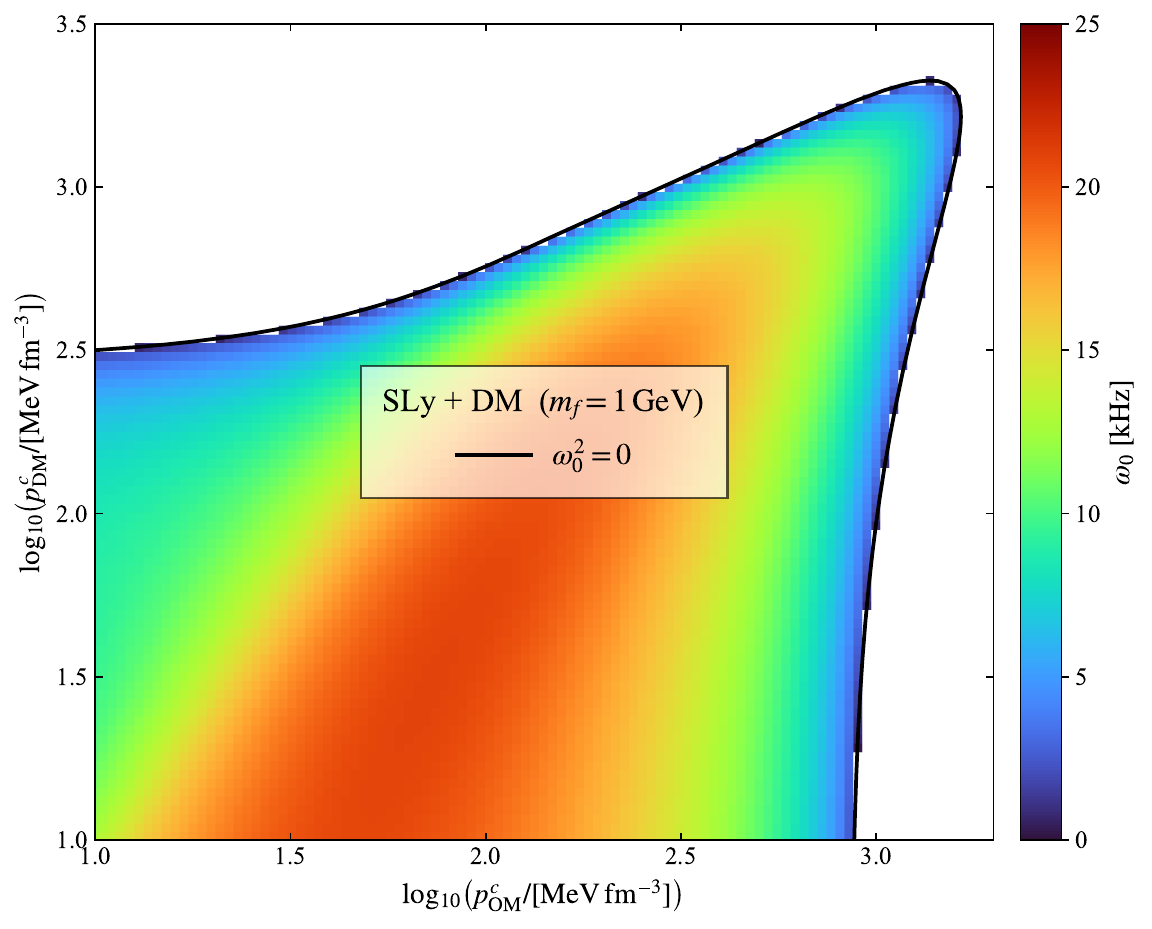}}
\caption{Central-pressure space ($p_{\rm OM}^{c}$,~$p_{\rm DM}^{c}$) for an OM SLy EoS admixed with free fermionic DM for $m_f=0.5$ GeV (left panel) and $m_f=1$ GeV (right panel) in order to compare with the results of Fig. 8 of Ref. \cite{Kain:2021}. The black curve indicates the maximally stable two-fluid configurations, where the squared fundamental-mode frequencies $\omega^2_{0}=0$ computed using the Generalized Residual Method (see main text). Finite positive values of $\omega_{0}$ are shown as a gradient of colors.}
\label{fig:sly_frequencies1}
\end{center}
\end{figure*}

To explore the two-dimensional space of equilibrium configurations,
the central pressures of both fluids are sampled over a prescribed
grid. Each grid point is evolved independently, making the
calculation naturally suitable for parallelization. The parameter
scan is therefore parallelized using the programming interface OpenMP in C++, while the stellar background and pulsation problem associated with each individual configuration are solved independently.

\section{Numerical test against\\ Kain's two-fluid FREQUENCIES}
\label{sec:results}

In order to validate our new two-fluid radial pulsation equations, a natural next step is to reproduce same results for the zero-mode frequencies $\omega_0$ in Fig. 8 of Kain's seminal work \cite{Kain:2021}. That seminal work employed for numerical benefit the analytic fit of the SLy EoS \cite{SLy:2004} for OM and a free Fermi gas \cite{Leung:2011,Leung:2012,Leung:2013} for DM with fermions masses of $m_f= \left\lbrace 0.5, 1, 2 \right\rbrace$ GeV. In order to do this, we reconstructed the corresponding central-pressure diagrams considering that in our formalism $X$= OM and $Y$= DM. For each pair of central pressures $(p^c_{\rm OM},p^c_{\rm DM})$, the two-fluid TOV Eqs. \eqref{eq:TOV1}--\eqref{eq:TOV2} and two-fluid Gondek Eqs. \eqref{eq:Gondekfirst}--\eqref{eq:Gondeksecond} are simultaneously integrated, as described in Secs.~\ref{sec:framework}--\ref{sec:numerical}.

Before describing our findings, we also considered two methods to validate our numerical results. The first one is the two-fluid turning point criterion of Ref. \cite{Kain:2021} based on determining the simultaneous extrema of the total gravitational mass $M$ and the separately conserved OM and DM fluid numbers $N_i$. More exactly, one scans all the central-pressure space parametrized by ${\bf p}=(p^c_{\rm OM}, p^c_{\rm DM})$, then choosing those configurations satisfying
\begin{equation}
\frac{dM}{d{\bf p}}=\frac{dN_{\rm OM}}{d{\bf p}}=\frac{dN_{\rm DM}}{d{\bf p}}=0.
\label{eq:genTP}
\end{equation}
Physically, Eq. \eqref{eq:genTP} allows us to draw a critical curve where all the levels curves of these three quantities are tangent simultaneously. See Ref. \cite{Kain:2021} for further details to construct the total fluid numbers $N_i$. In practice, the critical curve just indicates the values of ${\bf p}$ where the squared radial oscillation frequencies of the lowest modes change their sign, thus potentially being relate to radial instabilities. Interestingly, Refs. \cite{Kain:2021,Kumar:2025} found a perfect agreement between Eq. \eqref{eq:genTP} and the central-pressure values with $\omega^2_{n=0}=0$ at NS densities.

On the other hand, the computational cost required to solve Kain's two-fluid pulsation equation is high and usually the turning-point criteria is employed assuming that it will give the same stability results as radial oscillations. Instead, we preferred to generalize the so-called {\it residual method} of Refs. \cite{Mariani:2019vve,Zhang:2026ktx} where one starts by putting directly $\omega_0^2(p^c_{\rm OM},p^c_{\rm DM})=0$ into Eqs. \eqref{eq:Gondeksecond}. This lefts us with a system of four first-order differential equations for the Lagrangian displacements of each fluid. In practice, we evaluate the pressure displacements at the stellar surface for each combination of central pressures, i.e. if $R_{\rm OM} > R_{\rm DM}$, then we collect $\Delta p_{\rm OM} (R_{\rm OM};~\omega^2_0=0)$ until it changes its sign, thus indicating that the particular combination $(p^*_{\rm OM},~p^*_{\rm DM})$ satisfies the boundary condition $\Delta p_{\rm OM} (R_{\rm OM};~\omega^2_0=0)=0$. This leads us to interpret $(p^*_{\rm OM},~p^*_{\rm DM})$ as one of the maximally stable configurations. The same reasoning applies if $R_{\rm DM}>R_{\rm OM}$ for NSs with DM halos. Then, all the combinations of central pressures producing $\Delta p_i=0$ will draw a curve of maximal stability. See Refs. \cite{Mariani:2019vve,Zhang:2026ktx} for further details for one-fluid stars but ease generalization to two fluids. For all our results below, we found a perfect between the critical curves obtained from the residual and turning-point methods. Due to that, in our plots we do not present explicit results from the turning-point method in order to highlight the solutions from the oscillatory equations computing frequencies or the critical curve with $\omega^2_0=0$.

\begin{figure}[t]
\begin{center}
\includegraphics[width=0.5\textwidth]{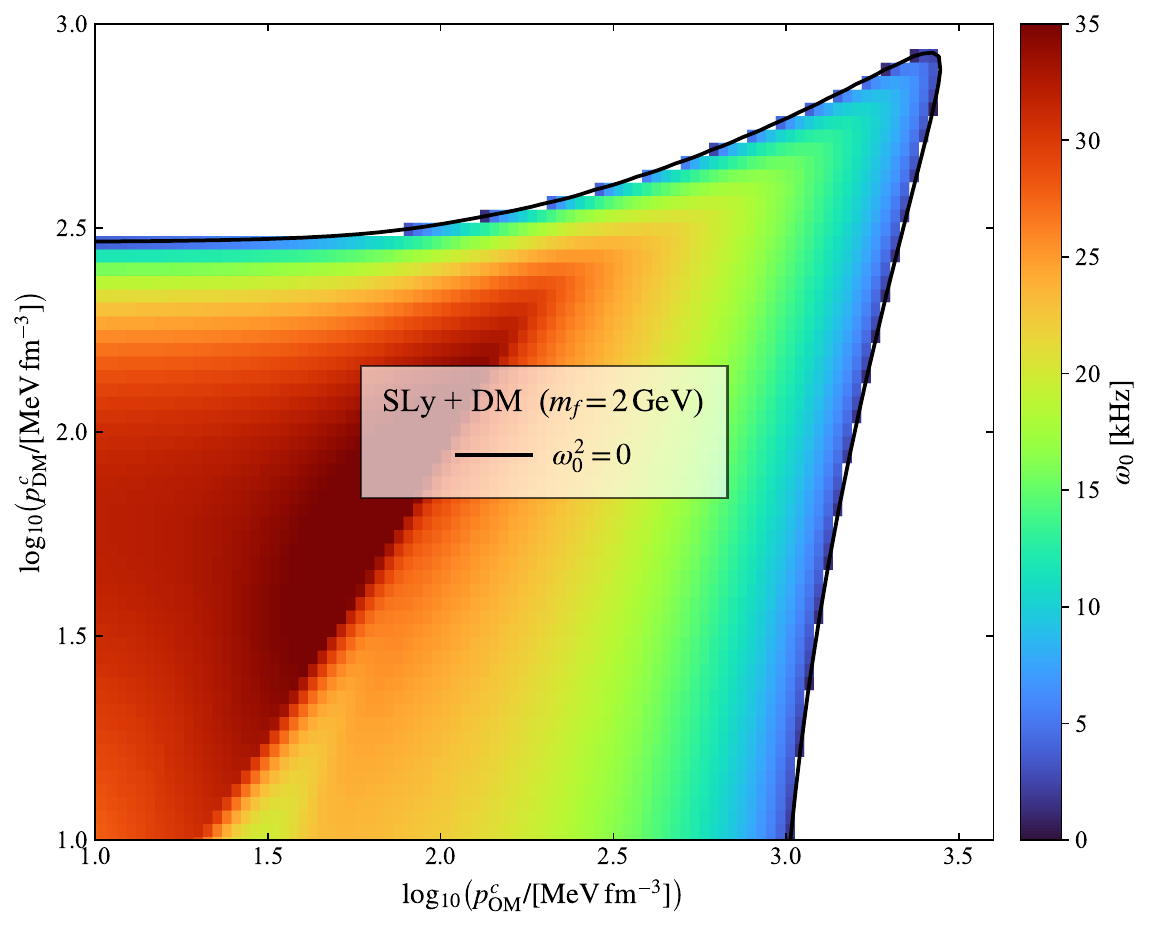}
\caption{Same as in Fig. \ref{fig:sly_frequencies1} but for $m_f=2~\mathrm{GeV}$.}
\label{fig:sly_frequencies2}
\end{center}
\end{figure}

\begin{figure}[t!]
\begin{center}
\includegraphics[width=0.5\textwidth]{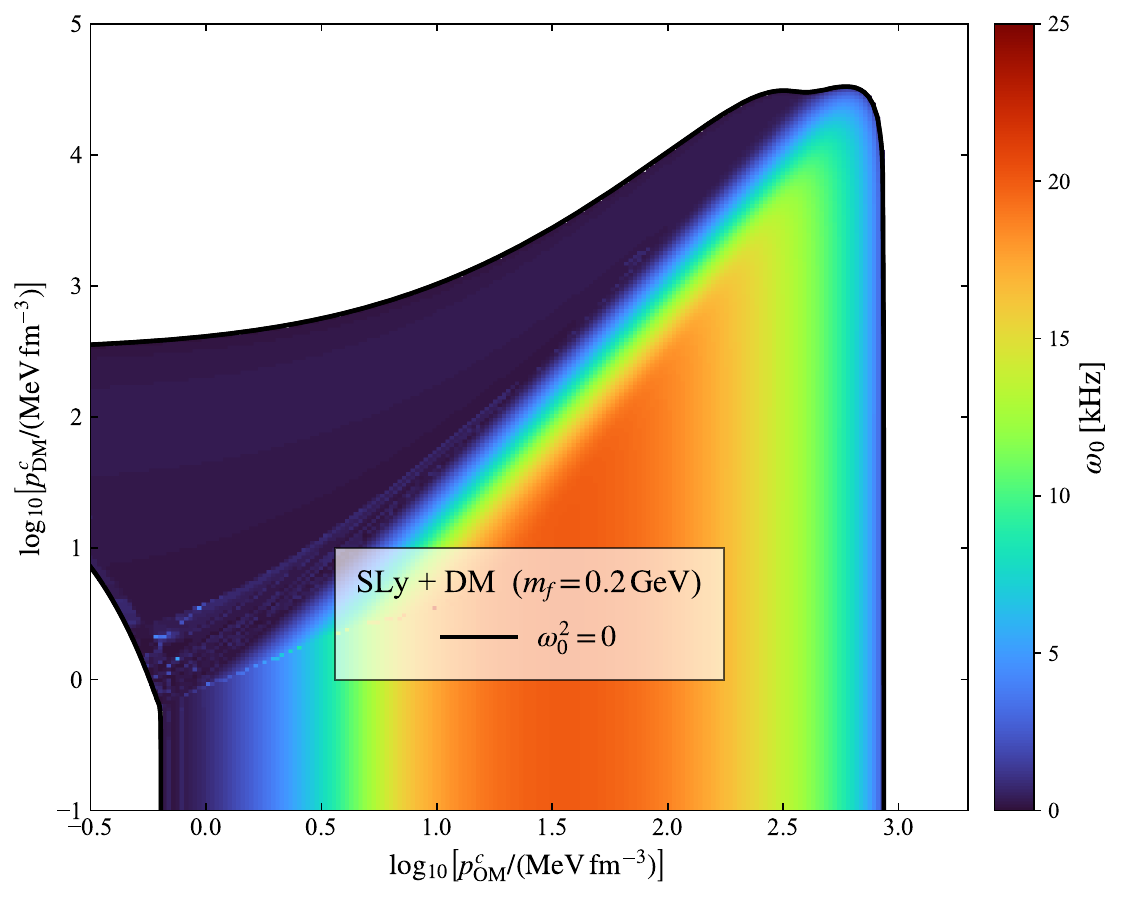}
	  \includegraphics[width=0.5\textwidth]{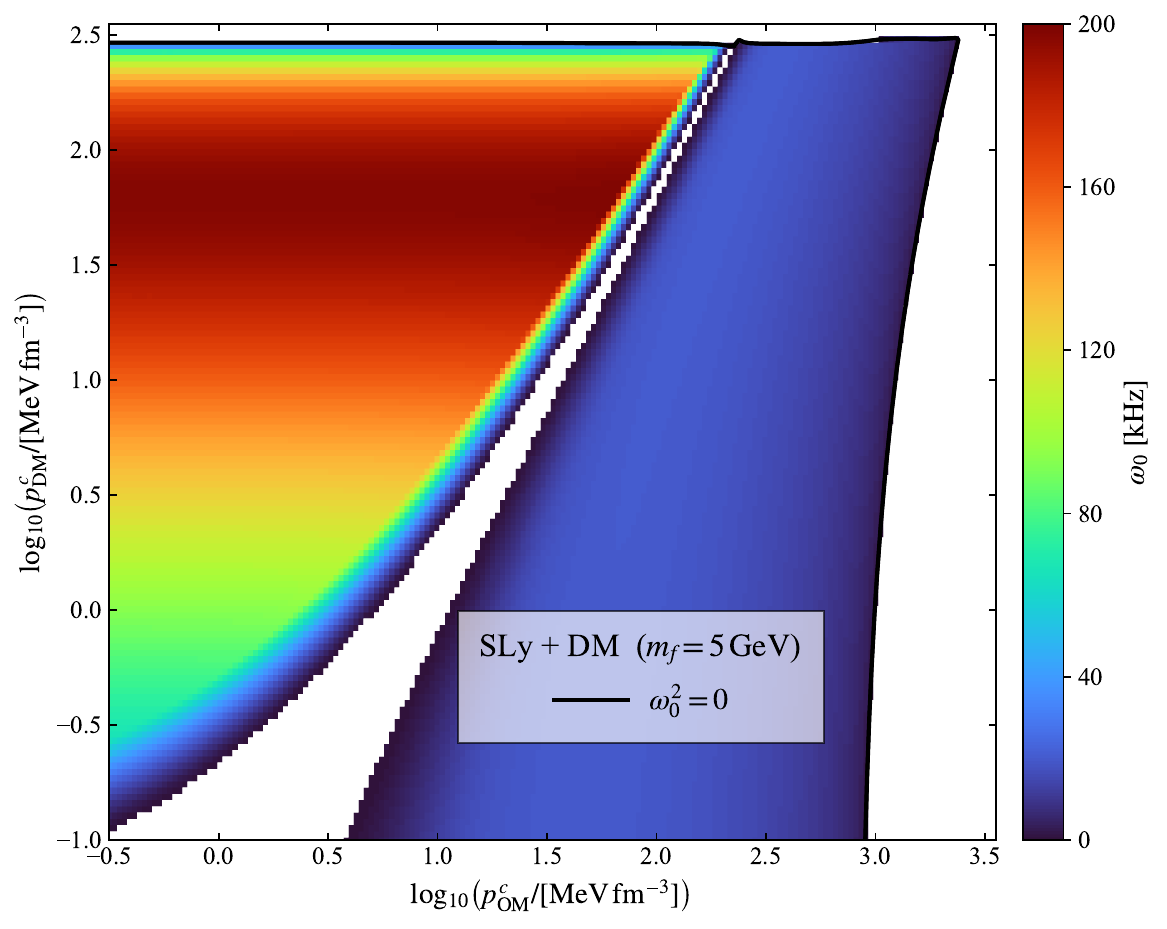}
\caption{Same as Fig. \ref{fig:sly_frequencies1} but for $m_f=0.2~\mathrm{GeV}$ (upper panel) and $m_f=5~\mathrm{GeV}$ (lower panel). Notice that these results should be compared with those of Fig. 2 in Ref. \cite{Kain:2021} obtained just by employing the two-fluid turning-point method.}
\label{fig:sly_parameter_space_extreme}
\end{center}
\end{figure}

\begin{figure}[t!]
\begin{center}
\includegraphics[width=0.5\textwidth]{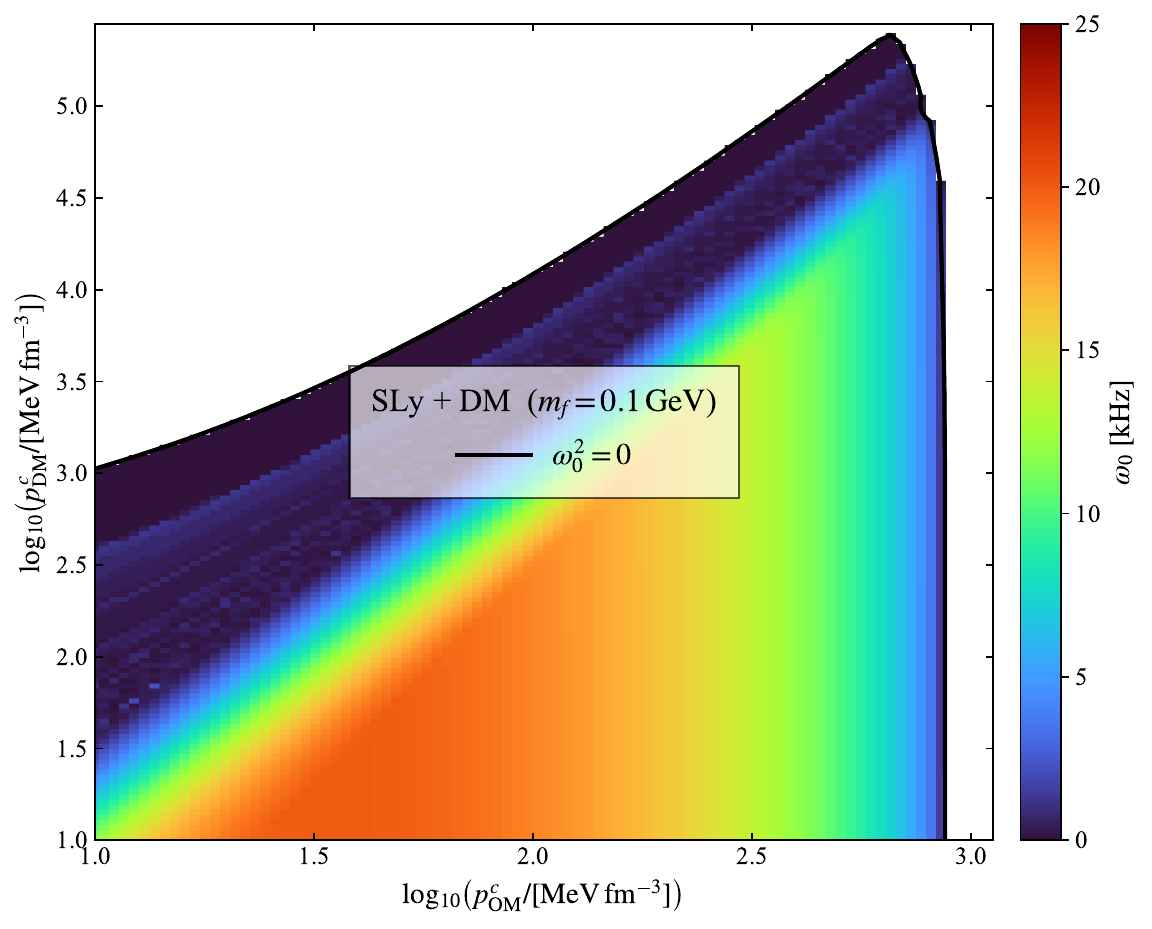}
	  \includegraphics[width=0.5\textwidth]{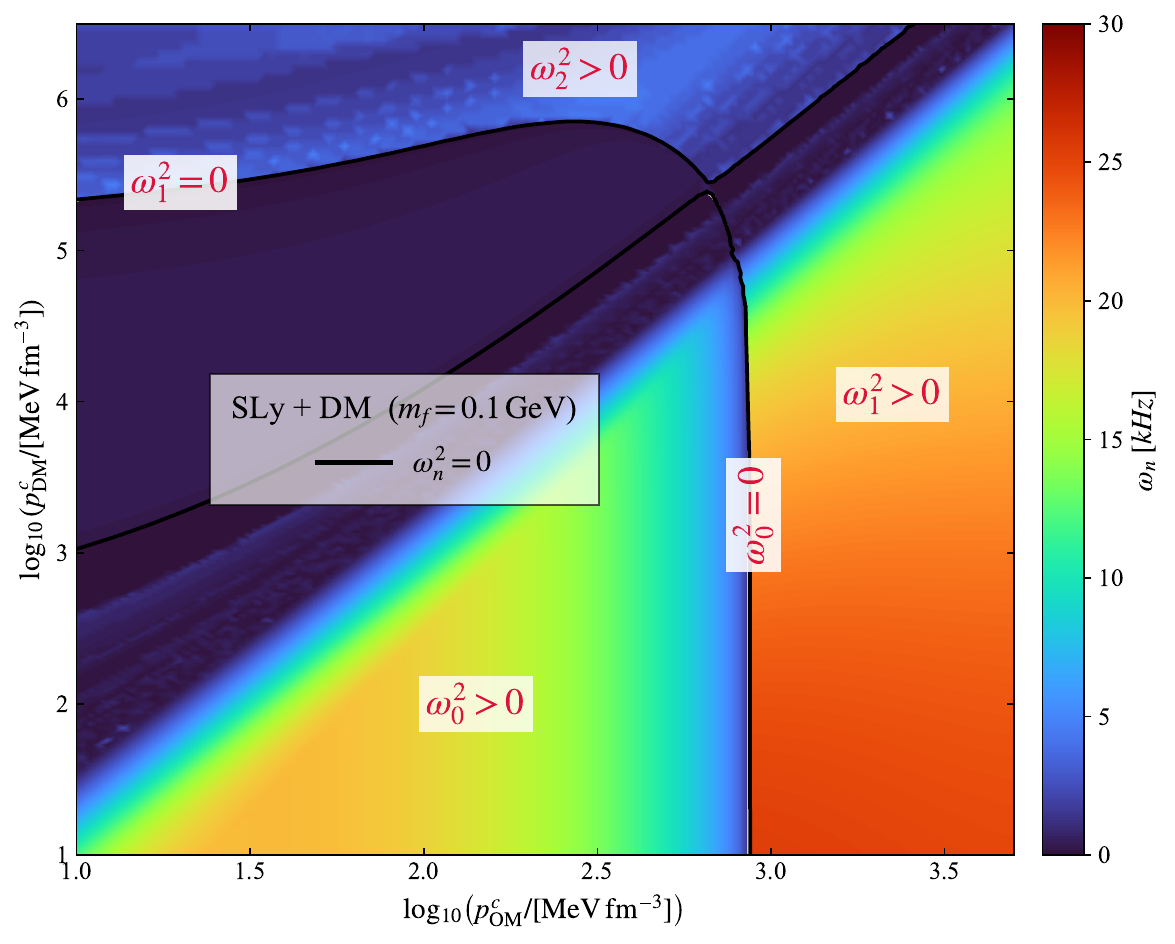}
\caption{Same as Fig. \ref{fig:sly_frequencies1} for $m_f=0.1$ GeV to test the improved numerical performance when solving the two-fluid Gondek equations. {\it Upper panel:} Results for the fundamental-mode frequencies $\omega_0$. {\it Lower panel:} Behavior of the fundamental mode ($n=0$) and first two excited modes ($n=1,2$) of oscillation, $\omega^2_n$, for larger $p^c_{\rm OM}$ and $p^c_{\rm DM}$. Notice that now solid black curves indicate the boundaries for which $\omega^2_{n=0,1}=0$, where even $\omega^2_0 \to \omega^2_1 \to 0$ for almost the same pressure but they avoid crossing.}
\label{fig:sly_parameter_space_extreme2}
\end{center}
\end{figure}

A comment on the computational time and cost is warranted. For the zero-mode frequency maps presented in Figs. \ref{fig:sly_frequencies1} to \ref{fig:sly_parameter_space_extreme2}, the computational time required to solve the two-fluid Gondek equations is at least 15–20 times shorter than that required by the Kain–Chandrasekhar system of Sturm–Liouville problems \cite{Jimenez:2026}, even when computing higher-mode frequencies. Both numerical codes were implemented in C++ and parallelized using OpenMP in an Intel Core i7 laptop. For example, generating the results shown in Fig. \ref{fig:sly_parameter_space_extreme2} took approximately 450 minutes using the second-order equations, compared with just 30 minutes using the first-order pulsation equations.

\begin{figure*}[t!]
\begin{center}
\hbox{\includegraphics[width=0.45\textwidth]{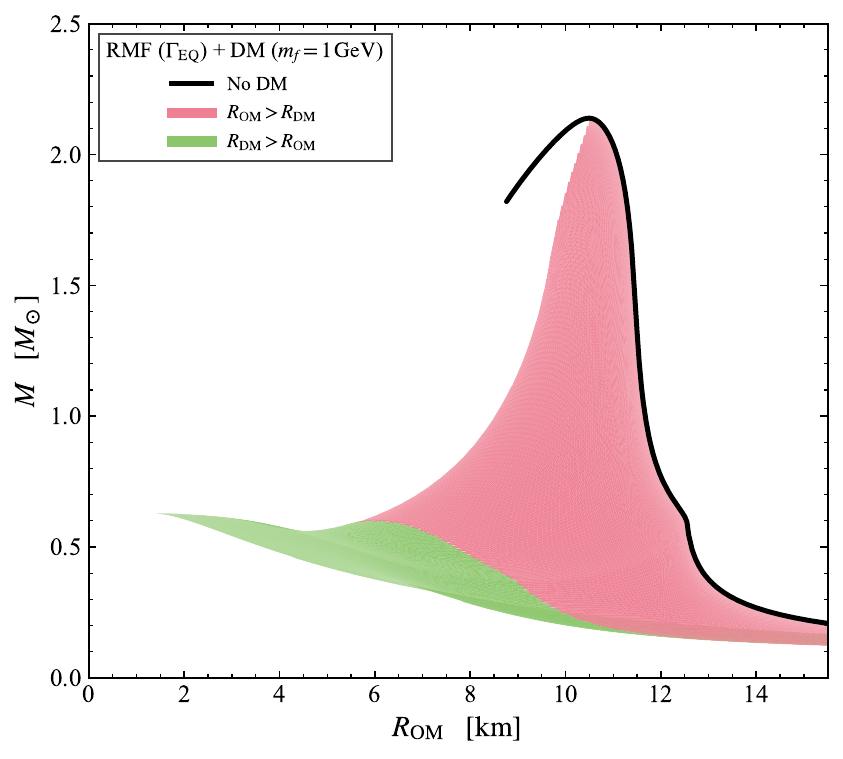}
	  \includegraphics[width=0.5\textwidth]{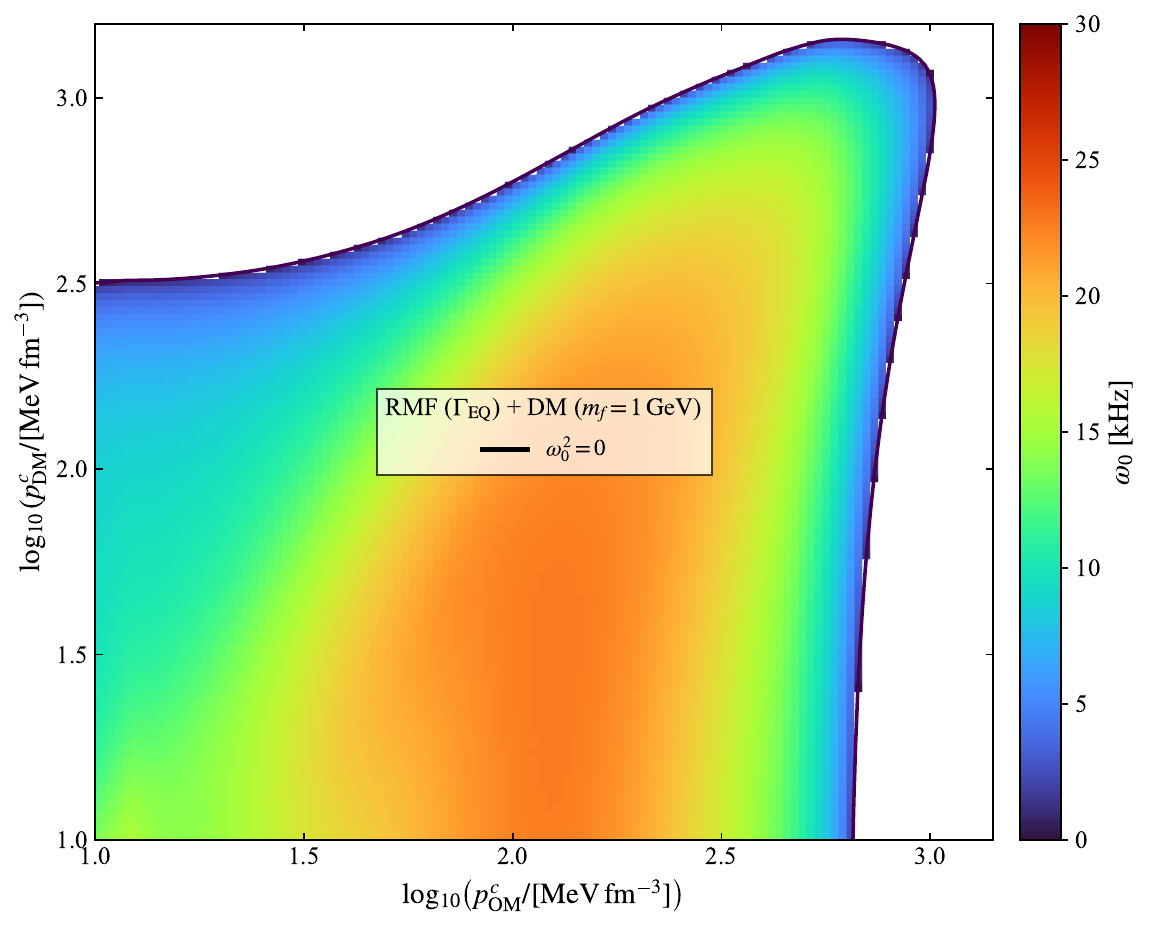}}
\hbox{\includegraphics[width=0.45\textwidth]{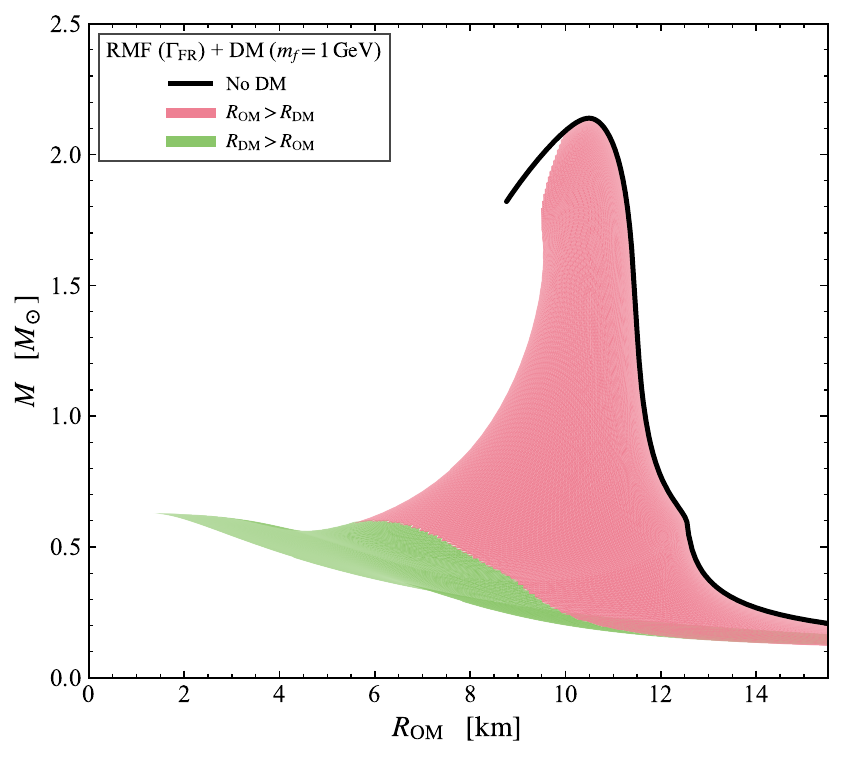}
	  \includegraphics[width=0.5\textwidth]{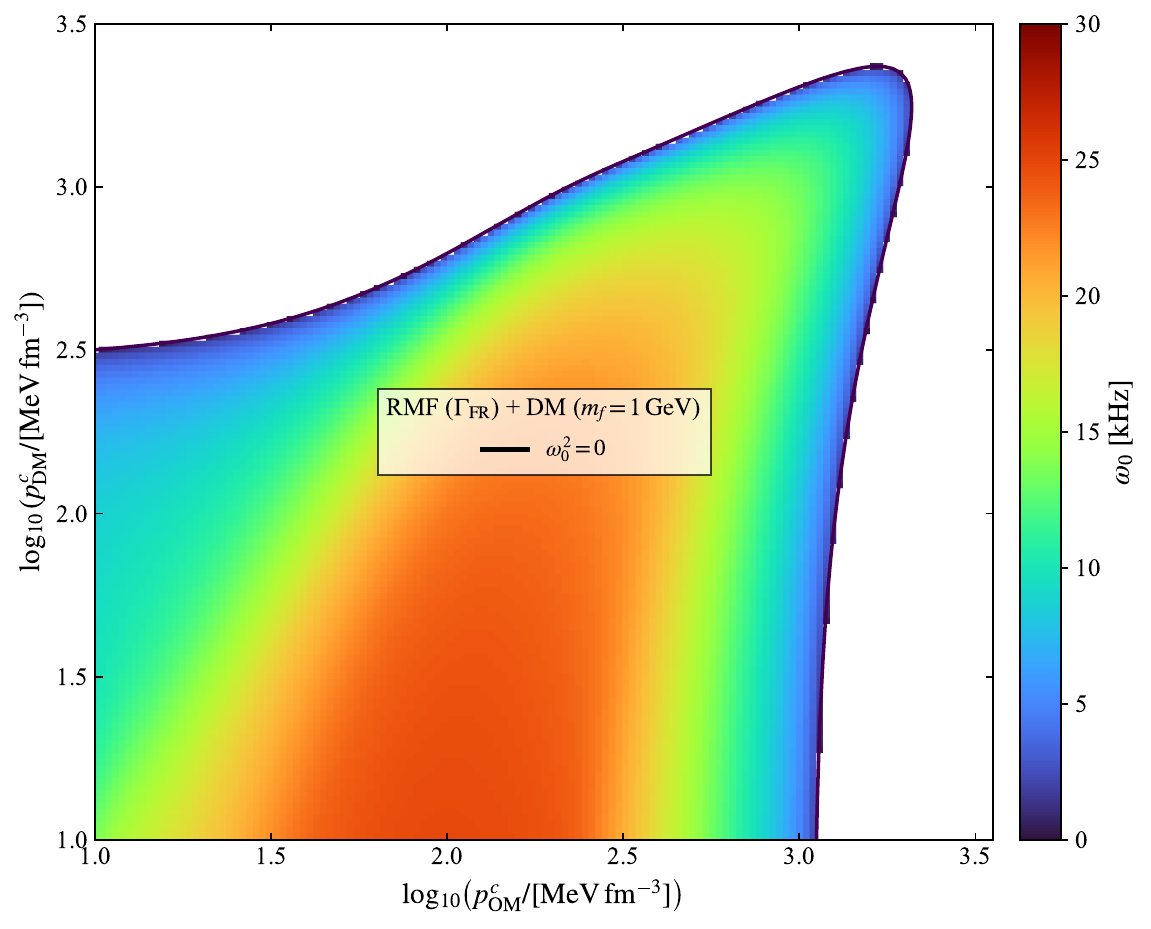}}
\caption{Comparison of radially stable mass-radius relations and corresponding frequency maps for an OM EoS obtained from relativistic mean field theory (RM) admixed with a DM fermion mass of $m_f=1~\mathrm{GeV}$. The upper panels show results when using $\Gamma_{\mathrm{EQ}}$, while lower panels when $\Gamma_{\mathrm{FR}}$ is employed. Besides, the light red regions indicate dynamically stable stars with $R_{\rm OM} > R_{\rm DM}$, whereas the green ones indicate the presence of DM halos satisfying $R_{\rm DM} > R_{\rm OM}$. Notice that inside the frequency maps, we show consistency results for the maximal stability curve using the two-fluid residual method with $\omega_0^2=0$.}
\label{fig:canullan_gamma_comparison}
\end{center}
\end{figure*}

As already discussed, our first comparison is presented in Figs. \ref{fig:sly_frequencies1} and \ref{fig:sly_frequencies2}, where the two-fluid residual method yields $\omega^2_0=0$ (black curve) for $m_f=0.5$, 1 and 2 GeV's. The agreement between the shooting method at the boundaries for the critical curve employed for calculating the frequency maps and the residual one (which agrees with the turning-point criteria) is far more better compared to the original Fig. 8 of Ref. \cite{Kain:2021} by looking at the negligible numerical oscillations due to the high central-pressure resolution allowed by the two-fluid Gondek equations, which does not require many numerical derivatives strongly dependent on the interpolation.

In order to further test the power of the new two-fluid pulsation equations, we present in Figs. \ref{fig:sly_parameter_space_extreme} and \ref{fig:sly_parameter_space_extreme2} our frequency maps for solutions that Ref. \cite{Kain:2021} did not show explicitly solving his oscillation equations but employing the turning-point technique in Fig. 2 for free fermionic DM. In the case of $m_f=0.2$, we highlight that we started the numerical integration from lower central pressures on purpose in order to observe the behavior described in Ref. \cite{Kumar:2025}, where the stability curve ends and an unstable region appears. Additionally, there are two maxima for high $p^c_{\rm DM}$ that are present in Kain's turning-point results but for us they appear shooting the eigenfrequencies with high pressure resolution. Besides, notice that for this low DM mass, a sizable region is in dark blue meaning very low oscillation frequencies which demands a good computational performance that, if not taken into account properly, might be discarded and understood as an unstable region in marked contradiction with the turning-point and residual methods. 

On the other hand, the case of $m_f=$ 5 GeV is presented in the lower panel of Fig. \ref{fig:sly_parameter_space_extreme}, where we can observe a separation within the stability region, being in marked contrast to Fig. 2 of Ref. \cite{Kain:2021} since there everything is continuous and stable according to the turning-point criteria. As previously discuss, this happens since as one decreases the central pressures or, equivalently, the gravitational masses, the turning-point method requires higher resolution to be reliable (as already reported in Ref. \cite{Kumar:2025}). In that sense, it is better to rely on the residuals and frequency maps which, even using high resolution in the Gondek equations, they do not yield fully smooth curve inside the whole region. Of course, one could increase the resolution but the physical trend is clear from our present central-pressure step size. As already indicated in Ref. \cite{Kain:2021}, the whole stability region (apart from the unstable white triangle) is separated in NSs having DM halos, i.e. the higher frequencies, whereas the NSs with small DM cores (due to the high $m_f$) have very low radial frequencies which, if not calculated with high resolution, could be discarded by the $\omega^2_0 \geq 0$ condition.

Figure \ref{fig:sly_parameter_space_extreme2} shows the two-fluid frequency map for the extreme case of $m_f=$ 0.1 GeV not explored in Ref. \cite{Kain:2021}. This DM admixed NSs represent an interesting case to test the two-fluid Gondek equations since the DM halos reach sizes sometimes 10 to 20 times larger than the OM radii while having sometimes maximal total masses of around 20 solar masses, thus requiring a high level of numerical radial resolution to know reliably if they are radially stable or not. Interestingly, now NSs with large DM halos have very small radial frequencies (dark blue in the frequency map) since the halos are light due to the low $m_f$. Without a proper resolution allowed by the novel two-fluid Gondek equations, these configurations could be no present in the shooting-method search even if the residual condition $\omega^2_0=0$ suggests their presence.

One can go even further by scanning larger central pressures and find the described behavior of the lower panel of Fig. \ref{fig:sly_parameter_space_extreme2}. Apart from the region related to stable configurations where $\omega^2\geq 0$, the excited modes are present and positive even if $\omega^2_0$ changes its sign for unstable pressures. In this unstable region, we show the behavior of the first excited squared eigenfrequencies being positive (with its values on the gradient on colors) until at high $p^c_{\rm DM}$ it reaches its zero value, $\omega^2_1=0$. From that point on, just the second and higher mode frequencies are positive, i.e. $\omega^2_{n\geq 2}\geq 0$. However, an interesting effect happens when $\omega^2_0 \to 0$ as well as $\omega^2_1 \to 0$ at high $p^c_{\rm DM}$. These frequencies reduce their value to zero while approaching never touch each other. This occurs in order to respect the ordering of eigenvalues typical of an Sturm-Liouville problem embodied in Eq. \eqref{eq:eigenvalue_spectrum} since the equality $\omega^2_0=\omega^2_1=0$ related to the intersection between zero frequencies for a given combination of pressures would violate this ordering. The broad phenomemon for finite $\omega^2_n$ is called avoided crossing and it was discovered for one-fluid stars in Ref. \cite{Gondek:1999}. We left a more detailed discussion on this point to Sec. \ref{sec:results_crossing}.

\begin{figure}[t]
\begin{center}
\includegraphics[width=0.5\textwidth]{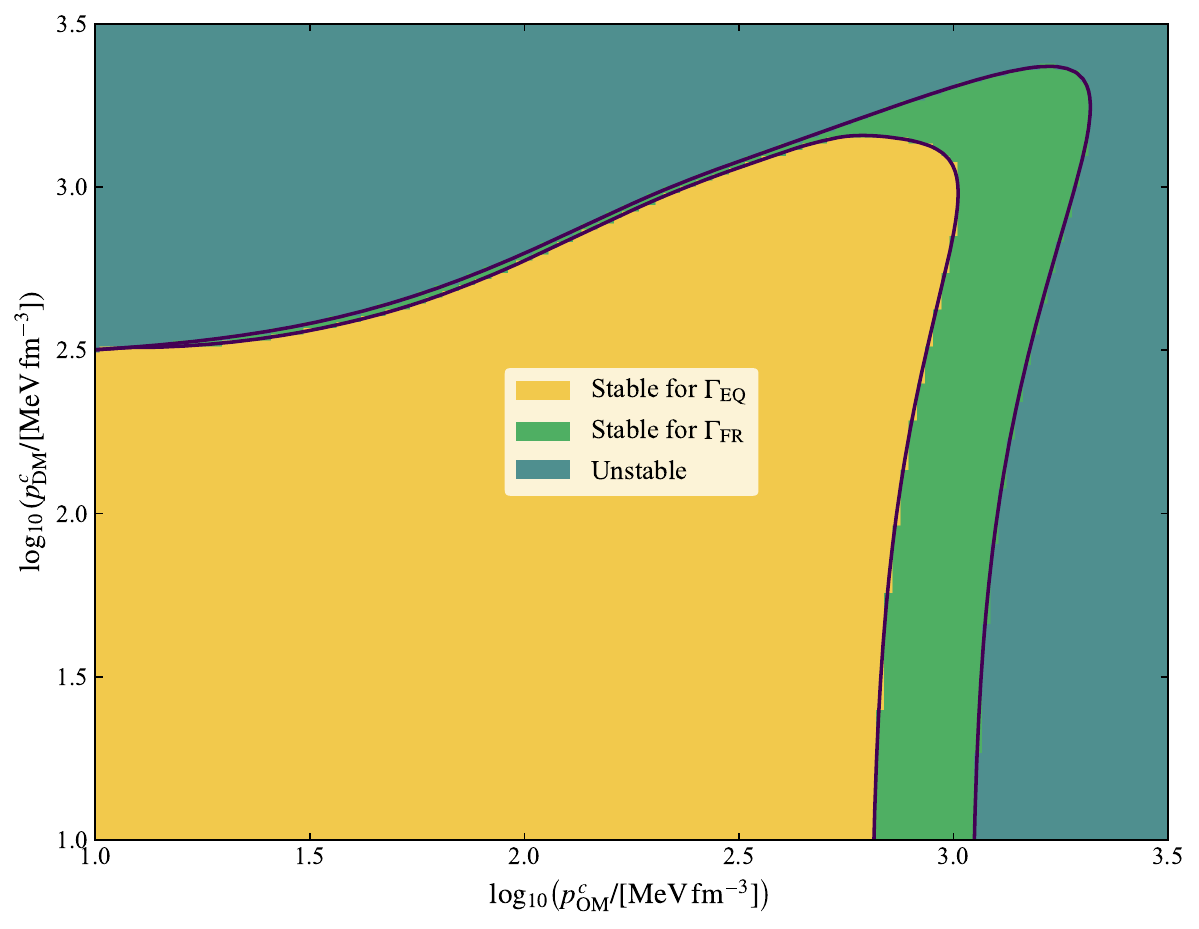}
\caption{Comparison between stability regions when using $\Gamma_{\rm EQ}$ (yellow region) and $\Gamma_{\rm FR}$ (light green region) according to the requirement that $\omega_0^2 > 0$ (colored interiors) or $\omega_0^2 = 0$ (black boundaries). The dark green region is unstable for both $\Gamma$'s since $\omega^2_0<0$. Notice that although the turning-point method agrees with results for $\Gamma_{\rm EQ}$, it manifestly disagrees for $\Gamma_{\rm FR}$.}
\label{fig:diferenciamartin}
\end{center}
\end{figure}

\begin{figure*}[t]
\begin{center}
\hbox{\includegraphics[width=0.5\textwidth]{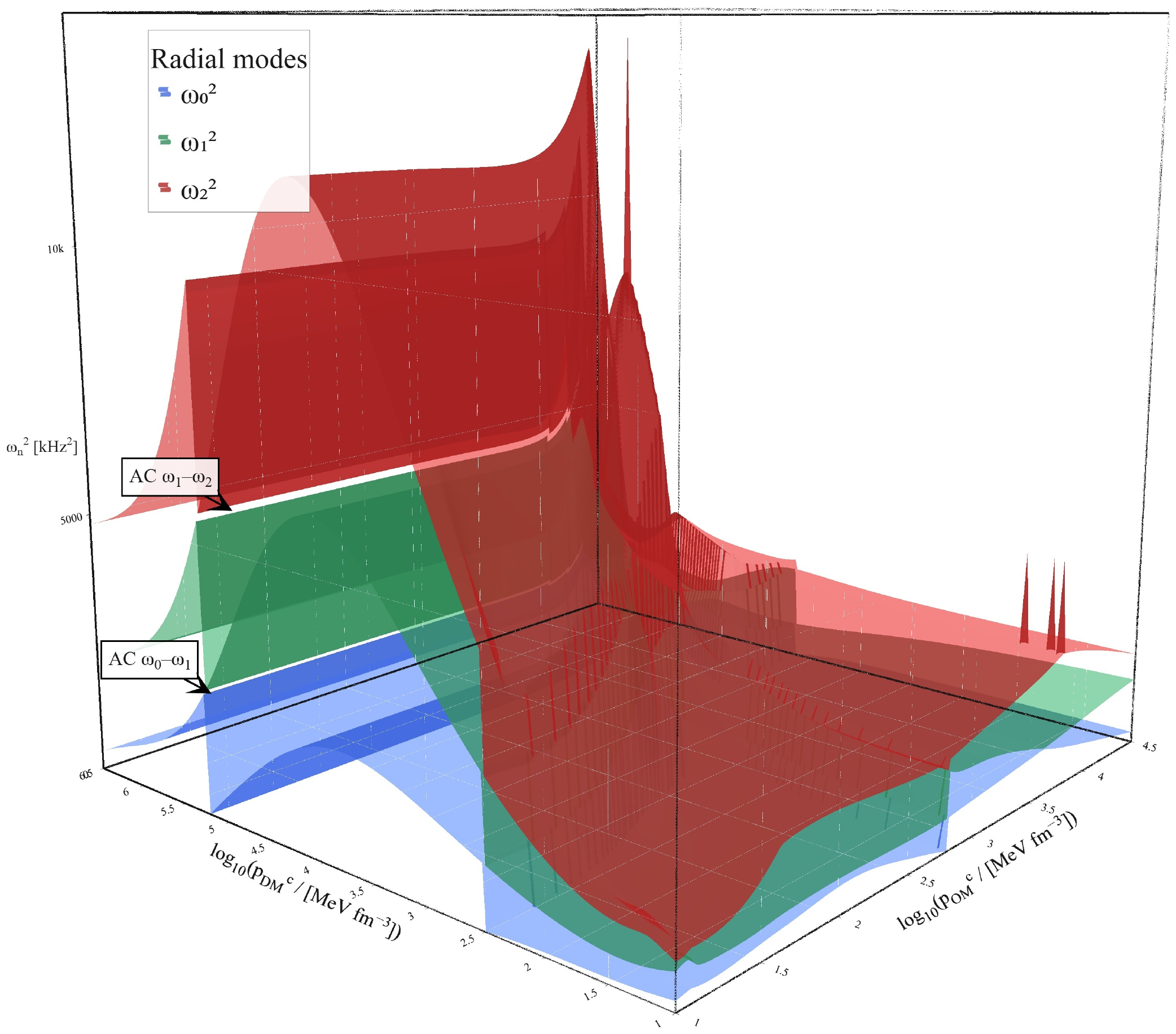}
\includegraphics[width=0.5\textwidth]{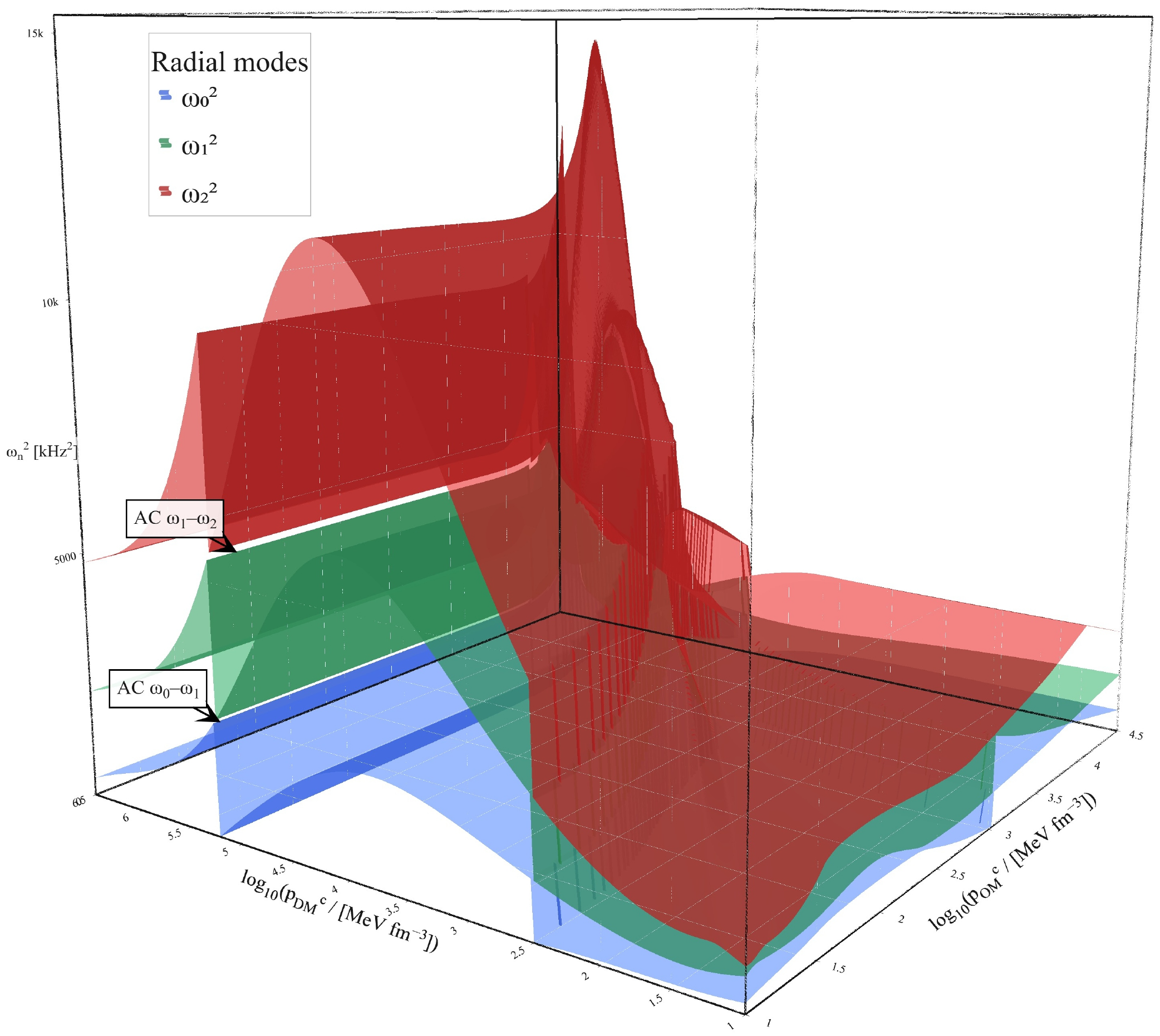}}
\caption{Three-dimensional behavior of the squared eigenfrequencies, $\omega^2_n~(p^c_{\rm OM},~p^c_{\rm DM})$, for the fundamental ($n=0$ in blue) and first excited ($n=1,2$ in green and red, respectively) modes in order to exhibit the avoided crossing phenomena present also in two-fluid stars. The arrows indicate the exact locations where this phenomena is explicitly manifested. The left panel displays results when using the $\Gamma_{\rm EQ}$ for the OM NH$\Delta 2$ EoS of Ref. \cite{Martin:2025} (see main text). On the right panel, we shows this 3D frequencies for the same EoS but now putting $\Gamma_{\rm FR}$ into the two-fluid Gondek equations.}
\label{fig:avoided_crossing3D}
\end{center}
\end{figure*}

\section{Static vs Dynamic Stability: \\The case of Frozen compositions}
\label{sec:results_canullan}

In recent times, there has been growing interest in the response of one-fluid hadronic NSs to radial disturbances when one additionally compares the reaction beta-equilibrium times, $\tau_{\rm reac}$, against the radial oscillation periods $\tau_{\rm osc}\sim 1$ \cite{Ghosh:2024auj,Martin:2025}. This happens because the complex particle composition, interaction channels and couplings might favor two extreme scenarios: one when $\tau_{\rm reac} \gg \tau_{\rm osc}$ or the opposite. The former situation is called the {\it rapid} conversion scenario (usually when electromagnetic or strong nuclear interactions are dominating), while last one is known as the {\it slow} conversion scenario. In the terminology of Refs. \cite{Ghosh:2024auj,Martin:2025}, the rapid conversion is also called the fully equilibrated case while the slow case is dubbed the {\it frozen composition} scenario.

Even without introducing phase transitions, like the hadron-quark deconfinement transition, these timescales affect directly the way one calculates a quantity related to the compressibility matter response to these radial disturbances, the so-called adiabatic index of OM being (notice that they are equivalent to Eqs. \eqref{eq:gamma} and \eqref{eq:adiabatic})
\begin{equation}
\Gamma^{\rm OM}_{\mathcal{C}}=\frac{n_{\rm OM}}{P_{\rm OM}} \left( \frac{\partial P_{\rm OM}}{\partial n_{\rm OM}}\right)_\mathcal{C},
\label{eq:gammaOM}
\end{equation}
where $\mathcal{C}$ represent the fully equilibrated (EQ) or frozen (FR) conditions. In the EQ case, one uses the same EoS, $p_{\rm OM}~(\epsilon_{\rm OM})$, used to solve the TOV equations, whereas for the FR case, one keeps as constant the particle fractions of the OM particles, $y^{\rm OM}_i=n_i/n_{\rm OM}$ (with $n_i$ as the OM particle densities), while taking the partial derivatives. Notice that for our two-fluid case with no interfluid interactions apart from gravity, the only conserved global charge of OM is the baryon number, so we can safely replace OM by B with a little care in these definitions e.g. $p_B$ represents baryon matter pressure. 

Besides, Ref. \cite{Martin:2025} proved that frozen compositions do not affect the one-fluid radial oscillation equations. Interestingly, one can easily prove from Eq. \eqref{eq:DeltaPX} combined with EoS like $p_X=p_X (\epsilon_X,~y^X_i)$ and following the approach presented in the Appendices of Ref. \cite{Martin:2025} that the same two-fluid radial oscillation equations remain unchanged with frozen compositions. This is done by starting from Eq. \eqref{eq:DeltaPX} to get the frozen pressure Lagrangian perturbation given by
\begin{equation}
\begin{split}
\Delta p_X ={}&
-p_{X}\Gamma_X
\Bigg[
\frac{e^{\Phi}}{r^2}
\partial_r
\left(r^2 e^{-\Phi}\xi_X\right)
\\
&\qquad
-4\pi r e^{2\lambda}
(\epsilon_{Y}+p_{Y})(\xi_Y-\xi_X)
\Bigg]
\\
&\qquad
+p_X \beta_{y^X_i}\Delta y^X_i,
\end{split}
\label{eq:DeltaPfr}
\end{equation}

where $\beta_{y^X_i}=(\partial p_X/\partial y^X_i)_{\epsilon_X,~y^X_j \neq y^X_i}$ (see Ref. \cite{Martin:2025}). A similar $\Delta p_Y$ can be deduced for fluid $Y$. The critical point is to notice that frozen compositions impose $\Delta y^X_i=\Delta y^Y_i=0$ in \eqref{eq:DeltaPfr}, thus recovering the original two-fluid Gondek oscillation equations. Therefore, if no multifluid interactions are present, then one just replaces $\Gamma_X \to \Gamma^X_\mathcal{C}$ (the same for fluid $Y$), where FR case represents the nontrivial choice. Notice that this allows to have frozen DM compositions proposed by some models \cite{Grippa:2024ach}. Clearly, microscopic interactions might sizeably change these conclusions but their study lie beyond the scope of the present work and they are left for future studies.

Thus, it is natural to also test our two-fluid Gondek equations comparing results for $\Gamma_{\rm EQ}$ vs $\Gamma_{\rm FR}$, where we drop the superindices OM in Eq. \eqref{eq:gammaOM} since we just consider the EQ and FR effects in the OM fluid. We do this by using the NH$\Delta 2$ EoS model of Ref. \cite{Martin:2025} for nucleons, hyperons, $\Delta$'s. One can see at their panel (d) of Fig. 3 the highly non-linear behavior of both types of adiabatic indices, where $\Gamma_{\rm FR}>\Gamma_{\rm EQ}$ is always true. This is manifested at their panel (h) after solving the one-fluid radial oscillation equations employing $\Gamma_{\rm FR}$, thus violating the one-fluid turning-point criteria to find the maximally stable mass, which now it is located beyond the maximum mass where $dM/dn_c=0$ (as also determined using $\Gamma_{\rm EQ}$).

We then probe if the same violation of the static stability criterion (the turning point method) is held for two-fluids by using that NH$\Delta 2$ EoS for the OM fluid with both adiabatic indices, while the DM is still a free gas of fermions with $m_f=1$ GeV. After solving the structural and pulsation equations, we show in Fig. \ref{fig:canullan_gamma_comparison} our two-fluid $M$ versus the visible OM radii $R_{\rm OM}$ for both scenarios (left panels). The black curve in the mass-radius diagram indicates no DM present at the stellar interior being stable up to the maximum mass configuration for $\Gamma_{\rm EQ}$ (left upper panels). As one increases $p^c_{\rm DM}$ from zero, the DM fluid starts to increase its size, thus compressing more matter close to the core which in turn reduces the OM radius $R_{\rm OM}>R_{\rm DM}$, thus making the total mass $M=m_{\rm OM} (R_{\rm OM})+m_{\rm DM} (R_{\rm DM})$ to be lower. After putting large $p^c_{\rm DM}$, one has DM halos and NS cores of around $R_{\rm DM} \sim 5 R_{\rm OM}$ since $p^c_{\rm DM} \gg p^c_{\rm OM}$. In other words, the total $M$ is basically dominated by the degenerate fermion gas since $M=m_{\rm OM} (R_{\rm OM})+m_{\rm DM} (R_{\rm DM})\sim m_{\rm DM} (R_{\rm DM})$, i.e. small $R_{\rm OM}$ yields low $m_{\rm OM}$. On the other hand, the frequency map on the right upper panel yields the characteristic critical close curve of stable DM admixed NSs in central-pressure space with maximal values of radial frequencies at around 22 kHz for intermediate central pressures (orange colors).

On the other hand, using $\Gamma_{\rm FR}$ favors stiffer stable one-fluid stars beyond the maximum mass. If one then adds DM to these hadronic NS configurations including the extended ones (lower panels), the resulting two-fluid DM admixed NSs is larger, as it can be seen close to the one-fluid maximum mass. Larger $p^c_{\rm DM}$ gives approximately the same results with slight modification for the onset to the DM halos when $R_{\rm DM}>R_{\rm OM}$. Interestingly, now the stable frequency map area is much larger compared to the fully EQ case and the maximal frequencies are around 27 kHz at low central DM pressures related to NSs with small amounts of soft DM while still having $R_{\rm OM}>R_{\rm DM}$ with $M\sim 1 M_\odot$. This happens because for these central densities the difference between $\Gamma_{\rm FR}$ is $\Gamma_{\rm OM}$ is maximal, as it can be seen in Fig. 3 of Ref. \cite{Martin:2025}.

These differences between stability regions are highlighted in Fig. \ref{fig:diferenciamartin}, where it is clear that using $\Gamma_{\rm FR}$ favors an increased region with $\omega^2_0\geq 0$ againts that of $\Gamma_{\rm EQ}$. One can see that at extremely low $p^c_{\rm DM}$, the maximally stable points disagree and for increasing DM pressures, this trend holds surpassing even those maximal $p^c_{\rm DM}$ with $\Gamma_{\rm EQ}$. Notice that if we would have used a DM frozen index, the stability space would have been increased even more. Besides, we verified that the turning-point methods agrees very well just for the results obtained with $\Gamma_{\rm EQ}$. In that sense, frozen compositions in two-fluid stars also break the validity of the generalized turning-point criteria, as proven for one-fluid NSs in Refs. \cite{Ghosh:2024auj,Martin:2025}.

\begin{figure*}[t!]
\begin{center}
\hbox{\includegraphics[width=0.5\textwidth]{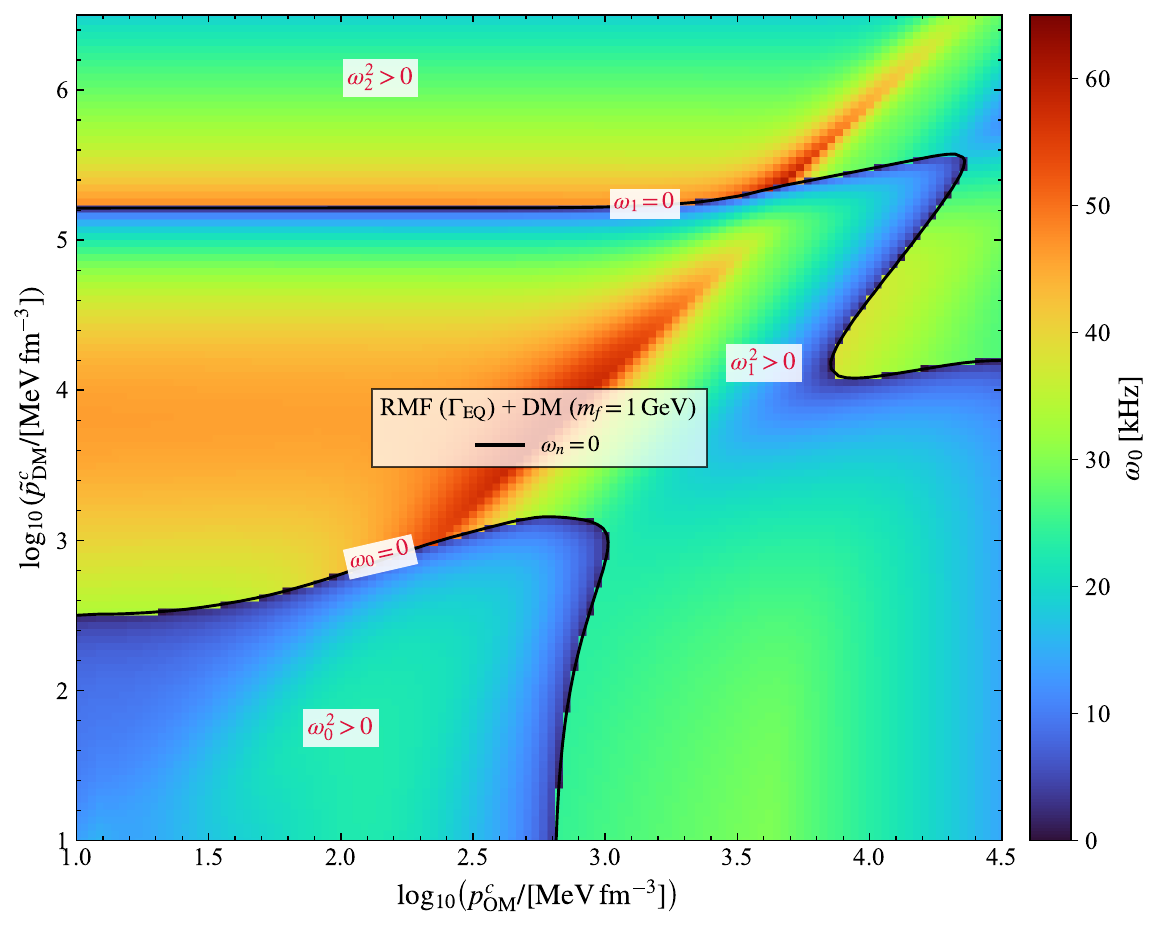}
	  \includegraphics[width=0.5\textwidth]{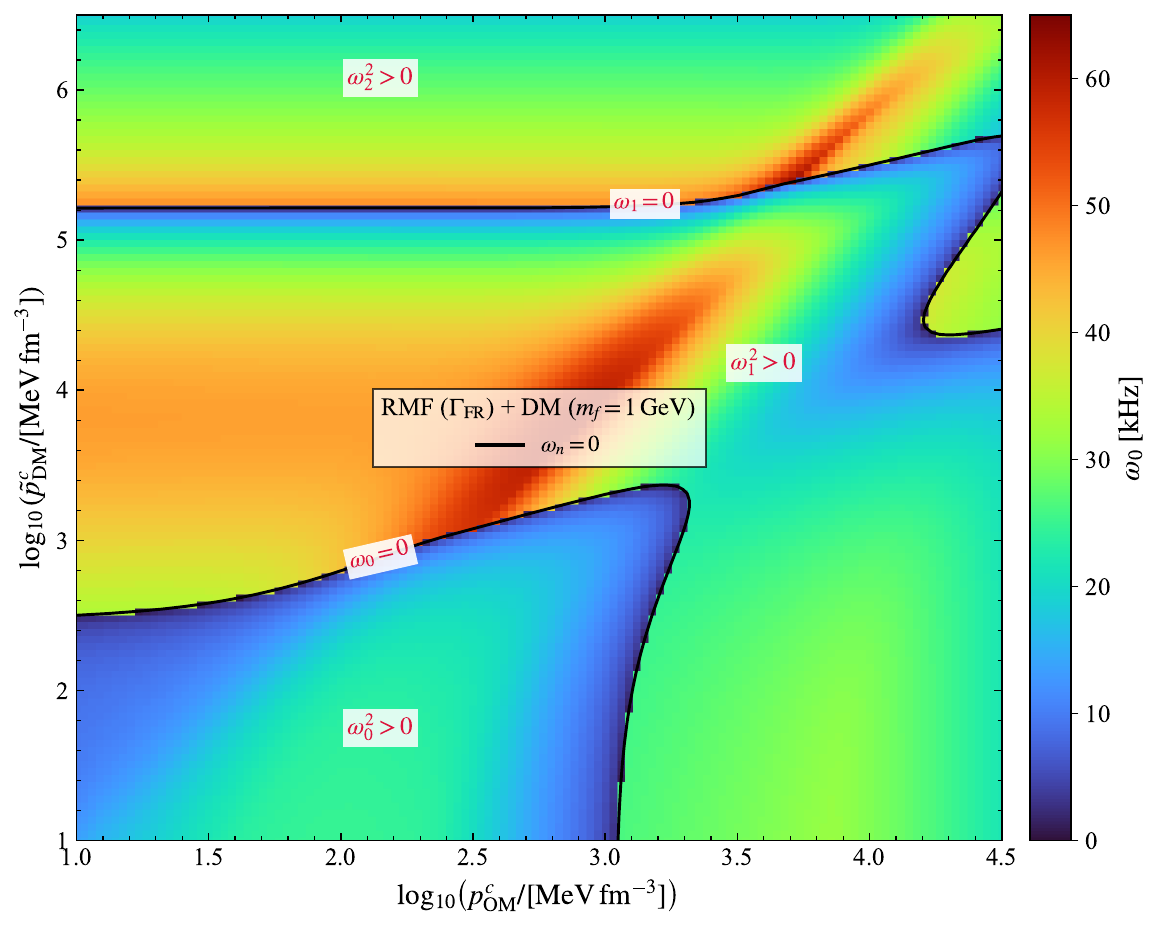}}
\caption{Two-dimensional proyection of Fig. \ref{fig:avoided_crossing3D} with the frequencies indicated by the gradient of colors on the right of each panel. Notice that the 3D $\omega_n (p_{\mathrm{OM}}^{c},~p_{\mathrm{DM}}^{c})=0$ curves are also manifested here for the fundamental ($n=0$) a first excited ($n=1$) modes. Generalizing results in previous plots, the solid black curves now indicate the residual-method boundaries for $\omega_0=0$ at NS central pressures and also $\omega_1=0$ for unrealistic high pressures. Interestingly, a marginal version of the avoided crossing phenomenon is present for the zero of the eigenfrequencies which tend to approach (mosly for the left panel with $\Gamma_{\rm EQ}$) without touching each other, i.e never yielding $\omega_0=\omega_1=0$ to respect the ordering of eigenvalues in the Sturm-Liouville problem.}
\label{fig:avoided_crossing2D}
\end{center}
\end{figure*}

\section{The Avoided crossing Phenomenom for two fluids}
\label{sec:results_crossing}

At the end of Sec. \ref{sec:results} we briefly discussed the ordering of the eigenvalues for our present two-fluid eigenvalue problem between the fundamental and $n$ excited modes, $\omega^2_0 < \omega^2_1 < \omega^2_2 < ... < \omega^2_n$, for the particular case of lowest mode eigenvalues approaching their marginal values but never crossing to respect that Sturm-Liouville ordering. A natural question would be to ask if this avoided crossing is valid also at finite values of $\omega^2_n$. In the case of single-fluid star, this was studied by one of the present authors (D. Gondek) in Ref. \cite{Gondek:1999}, where she discovered that the radial frequencies for the lowest modes of neutron and hybrid stars might approach at intermediate central densities but never cross for the same central density. This happens because the oscillation modes are coupled which in turn leads them to satisfy the ordering of eigenvalues (see Ref. \cite{Gondek:1999} for further discussions).

In order to verify if in our two-fluid situation this avoided crossing phenomena occurs, we present in Fig. \ref{fig:avoided_crossing3D} plots in 3D for the behavior of the lowest-mode squared frequencies when using the NH$\Delta 2$ EoS with $\Gamma_{\text{EQ}}$ (left panel) and $\Gamma_{\text{FR}}$ (right panel). We first traverse the entire central-pressure space with a very small stepsize in order to avoid high-mode numerical instabilities that of course are sizably reduced when using the first-order two-fluid Gondek equations. Apart from displaying the values of the frequencies, care must be taken when also analyzing the eigenfunction to actually see if the frequencies correspond to the expected number of nodes. Then, one can see the arrows in these plots that indicate the starting regions at low $p^c_{\rm DM}$ where the two-fluid avoided crossing is clearly manifested. Notice that the qualitative results between both $\Gamma$'s are the same although for $\Gamma_{\rm FR}$ the frequecies are higher just for $n=2$ but lower for $n=0$ as expected to reach the instability curve at lower $p^c_{\rm OM}$. To clarify this last point, we show in Fig. \ref{fig:avoided_crossing2D} the contour curves for the previous 3D plots, where the marginal stability $\omega_0=0$ is actually farther to $\omega_1=0$ for $\Gamma_{\rm EQ}$, than for $\Gamma_{\rm FR}$ (see the values of the peaks). Of course, the fact that they approach too much or not is EoS as we saw in Sec. \ref{sec:results} for the OM SLy EoS.

In general, the appearance of the avoided crossing demonstrates that the whole stellar radial modes cannot be interpreted as independent oscillations of the two fluids. Instead, gravitational coupling allows the modes to hybridize when their characteristic frequencies become comparable. Then, the resulting mode mixing constitutes a direct manifestation of the coupled nature of the two-fluid stellar configuration, instead of just the crust-core coupling with and without a phase transition in single-fluid NSs, as reported in Ref. \cite{Gondek:1999}.

\section{Summary and outlook}
  \label{sec:summary}

We derived a first-order version of the two-fluid system of second-order radial oscillation equations obtained by B. Kain \cite{Kain:2020} who generalized the one-fluid Chandrasekhar's approach for two independent Lagrangian displacements. Since solving these equations require high computational cost when employing realistic (tabulated) EoSs due to the repetitive use of interpolations of the TOV solutions as well as first and second order derivatives of these interpolated solutions, we decided to instead follow the work of Gondek et al. \cite{Gondek:1997} for one-fluid stars, where a couple of first-order equations need to be solved for a normalized Lagrangian displacement $\xi=\Delta r/r$ and for the pressure $\Delta p$. In the case of two fluids, one has ($\xi_i$, $\Delta p_i$) with $i=\left\lbrace X,Y \right\rbrace$ representing the pair of fluids interacting just gravitationally. 

In that sense, the main finding of the present work are Eqs. \eqref{eq:Gondekfirst}--\eqref{eq:Gondeksecond}, as derived by two independent methods in Sec. \ref{sec:framework}: one following the historial approach starting with the Chanmugan variable transformation to then arrive at the Gondek equations, whereas the other starts directly from the Einstein equations and conservation laws of the total energy-momentum tensor as well as total particle numbers and thermodynamic relations.  

As it can be seen in the new two-fluid Gondek system, the effects of one fluid affecting the other in these equations are few and they enter in a straighforward manner that allows simple modifications of the Gondek one-fluid equation to study the radial stability of two-fluid NSs. Besides, they avoid derivatives of  the adiabatic index, while their boundary conditions can be imposed directly on the perturbation variables without requiring higher-order derivative conditions, in marked contrast to the Kain's equations being sensitive to the interpolations and which forbids systematic treatments of a large range of parameters as one can realize due to the few works in the literature solving these equations \cite{Kain:2020,Kain:2021,Kumar:2025}.  Interestingly, the equations can be naturally expressed in matrix form for the radial coordinate, allowing a direct implementation since numerical programming languages are well prepared to deal more efficiently with these systems.

We tested the reliability of our novel framework by solving the two-fluid equations not just for an analytical EoS (like the nuclear SLy EoS for ordinary matter employed in Ref. \cite{Kain:2021}), but also a tabulated EoS from Ref. \cite{Martin:2025}. Using this hadronic EoS obtained from the Walecka model in relativistic mean-field approach had a double purpose: i) quantify the differences between using a tabulated adiabatic index in full beta equilibrium ($\Gamma_{\rm EQ}$) versus using another considering a frozen-composition scenario ($\Gamma_{\rm FR}$), and ii) explore the avoided crossing in two-fluids. For i), we found that if one uses $\Gamma_{\rm EQ}$ there is perfect agreement between the turning-point method and two-fluid radial pulsations but, if instead one used $\Gamma_{\rm FR}$, the turning-point method fully disagrees with radial oscillations even when adding DM. It is relevant to highlight at this point that such frozen systems have delicate behavior of their $\Gamma_{\rm FR}$ (due to the appearance of several hadrons at increasing densities) for which the Gondek formalism is fully prepared since does not take derivatives of them. For ii), we discovered in a 3D plot the two-fluid generalization of the avoided crossing phenomena, being first reported in the single-fluid case in Ref. \cite{Gondek:1999}. Since now $\omega^2_n~(p^c_{\rm OM}, p^c_{\rm DM})$, one needs to scan larger values of $\omega^2_n$ to compute reliably the first excited two modes $n=1,2$ and see in a 3D plot if actually, for instance, the $\omega^2_0$ avoids crossing with $\omega^2_1$ even when approach each other with crossing their values. Finding this phenomena was just possible because the two-fluid Gondek equations allow us to perform such precise calculations (the avoided crossing) without unrealistic computational cost.
  
Potential extensions of the present work include a generalization our two-fluid equations to multifluid systems by following one of our two procedures. However, as far as we know, three- or four-fluid scenarios have no relevance for current astrophysical systems. Besides, as originally done in Ref. \cite{Gondek:1999} for single fluids, the radial stability of protoneutron star interiors admixed with DM depends strongly on the various adiabatic indices (with fixed lepton fractions and entropies per baryon), which can be more reliably studied numerically within our new framework. Finally, our formalism is ready to be applied to DM admixed NSs, where the OM fluid contains a first-order phase transition, where the phase conversion dynamics can be immediately implemented into the present two-fluid Gondek equations \cite{Pereira:2018}, something that we left for future work.
  
\begin{acknowledgments}
The authors would like to thank Martin Canullan-Pascual for sharing data for an EoS with frozen composition and useful discussions. The authors also thank Oscar Pastor for the fruitful discussions and suggestions. J.C.J. is supported by Conselho Nacional de Desenvolvimento Científico e Tecnológico (CNPq) with Grants No. 151390/2024-0 and a grant from the APS-EPS-FECS-ICTP Travel Award Fellowship Programme (ATAP), Trieste, Italy. J. C. J. also acknowledges the kind hospitality of the Center for Nuclear Research at Kent State University, where part of this work was done. 
\end{acknowledgments}  

\end{document}